\documentclass[11pt]{article}
\usepackage[margin=1in]{geometry}
\usepackage[T1]{fontenc}
\usepackage[utf8]{inputenc}
\usepackage{lmodern}
\usepackage{microtype}
\usepackage{amsmath,amssymb,amsfonts}
\usepackage{graphicx,booktabs,tabularx,array}
\usepackage{threeparttable}
\usepackage[authoryear,round,semicolon]{natbib}
\usepackage{url}
\usepackage{xurl}
\usepackage[hidelinks,hyperfootnotes=false]{hyperref}
\usepackage{caption}
\usepackage{setspace}
\usepackage{enumitem}
\usepackage{float}
\usepackage{placeins}
\usepackage{xcolor}
\usepackage{needspace}
\usepackage{tikz}
\usetikzlibrary{positioning,arrows.meta,calc}
\newcommand{\ROI}{\mathrm{ROI}}
\newcommand{\mROI}{\mathrm{mROI}}
\newcommand{\RB}{\mathrm{RB}}

\newcommand{\Normal}{\mathcal{N}}

\title{Spending patterns, panel size, and ROI recovery in Bayesian marketing mix models: A simulation study}
\author{
\begin{tabular}[t]{@{}c@{}}
\textbf{Adrian Quintero}\thanks{Corresponding author.} \\
Blend360, Bogot\'a, Colombia \\
\texttt{adrian.quintero@blend360.com}
\end{tabular}
\hspace{3em}
\begin{tabular}[t]{@{}c@{}}
\textbf{Emmanuel Lesaffre} \\
I-BioStat, KU Leuven, Belgium \\
Department of Statistics and Actuarial Science \\
Stellenbosch University, South Africa \\
\texttt{emmanuel.lesaffre@kuleuven.be}
\end{tabular}
}
\date{}
\begin{document}
\maketitle
\begin{abstract}
Bayesian marketing mix models (MMMs) are widely used to estimate advertising returns. Total return on investment (ROI) depends on how revenue responds as spending falls toward zero, a range that always-on channels never reach. Using a simulation study with a correctly specified model, we examine how well total and marginal ROI (mROI) can be recovered, and how this depends on spending schedules, saturation, carryover, signal strength and panel size. Under always-on spending, mROI was recovered well but total ROI was not, especially when media signals were weak. In our reference design, mean ROI bias was $-9.7\%$, against $-2.0\%$ for mROI, and the magnitude and direction of ROI bias depended on the saturation prior. With the same total budget, a four-week annual blackout reduced ROI bias to $-3.6\%$, about as much as tripling the number of regions, and made the estimate much less sensitive to this prior. In national aggregate data, synchronized dark weeks kept ROI recoverable where always-on spending did not. Dark weeks can, however, lower revenue per dollar. Analysts should assess the reliability of total ROI and mROI separately, check how close adstock-adjusted exposure comes to zero, and examine saturation priors in spending units.
\end{abstract}

\section{Introduction}

For a marketing channel that advertises every week, how much of its observed revenue would have been generated without advertising? Marketing mix models (MMMs) address this question by combining sales or revenue, advertising expenditure, and other demand drivers to estimate channel contributions and inform allocation decisions \citep{hanssens2001market,jin2017bayesian,chan2017challenges}. Advertising returns are hard to measure, even in large randomized experiments \citep{lewis2015unfavorable,gordon2019comparison}. Many channels, particularly digital ones such as paid search and social media, run continuously, so their spending is rarely or never zero. Even when expenditure varies, it may remain within a narrow range \citep{chan2017challenges}. For MMMs, a further difficulty is that, for such always-on channels, answering this counterfactual question requires more than predicting revenue at familiar spending levels: it requires estimating the response at zero advertising, which lies outside the observed expenditure range.

Two return measures answer different questions. Total revenue-based ROI, often called return on ad spend (ROAS), compares a channel's modeled contribution with the counterfactual of no advertising and informs whether to retain the channel. Marginal ROI (mROI), on the other hand, describes the revenue change from a small increase in the observed spending schedule and informs where the next dollar should go. When spending remains in a saturated range, factors such as baseline demand, advertising amplitude, and saturation can offset one another while producing nearly identical fitted responses. Such curves may agree on mROI but disagree substantially on total ROI.

Standard MMMs assume that a channel contributes nothing at zero exposure, so its contribution curve starts at zero. With always-on spending, however, the data say little about how that curve rises between zero and the lowest observed exposure. Because the parameter combinations described above fit the observed range almost equally well, the likelihood is nearly flat along them, and the prior strongly influences where the posterior settles in those directions. An MMM may thus fit observed revenue and mROI well while misstating a channel's total contribution.

Always-on advertising is the most challenging case for estimation along a continuum of spending patterns. Occasional dark weeks (weeks without spending), longer blackouts and regular on--off schedules offer different amounts of information about the response near zero. Because carryover persists after spending stops, the crucial quantity is how low adstock-adjusted exposure falls, not simply the number of weeks without spending. Panel size offers another source of information: additional regions provide geographic contrasts \citep{sun2017geo}. Lift experiments can provide external evidence on a channel's incremental contribution \citep{zhang2024returnpriors}. 

Bayesian methods suit marketing settings with limited data and multiple information sources \citep{rossi2003bayesian}. MMM research has developed models for carryover and saturation \citep{jin2017bayesian,sun2017geo}, hierarchical effects and sign restrictions \citep{wang2017hierarchical,chen2021hierarchical}, and time-varying media effects \citep{gallego2019assessing,ng2024time}, and recent studies address nonlinear identification, correlated media and confounding \citep{dew2024broken,heusch2026structural,wong2026interactions,benhammouda2025multicollinearity}. The advertising-scheduling literature, by contrast, has focused on advertising effectiveness and optimal pulsing \citep{sasieni1971optimal,mahajan1986advertising,feinberg1992pulsing,naik1998planning}. How spending timing affects the \emph{recovery} of model-based returns has received little systematic study.

Simulation studies of MMMs have mainly evaluated estimation and the value of additional information. With two years of weekly national data, \citet{jin2017bayesian} found that the saturation curves of the simulated media were underestimated; \citet{sun2017geo} found lower ROAS bias and uncertainty in geo-level than national models; \citet{franses2021temporal} examined carryover recovery under temporal aggregation; and \citet{liu2014media} evaluated parameter reconstruction and budget reallocation in a top-down MMM. None of these studies systematically compares fixed-budget spending schedules or evaluates ROI credible-interval coverage. To our knowledge, no study has jointly evaluated how spending schedules and panel dimensions affect total and marginal return recovery, response-parameter bias and credible-interval coverage in Bayesian MMMs.

Open-source tools such as Google's Meridian, Meta's Robyn and PyMC-Marketing have made MMMs widely accessible, and \citet{runge2026opensource} call for more parameter-recovery studies of these tools. Our contribution is to show how spending schedules affect return recovery even when regional response curves are correctly specified and spending is independent of unobserved demand. We simulate regional panels and fit a geo-level Bayesian MMM in PyMC-Marketing \citep{Dean2026}, using its default media priors as a transparent benchmark. Across scenarios, we vary the shape of the response curve, the spending schedule and the panel size, check robustness to region-specific media effects, and test sensitivity to the saturation prior.

The paper reports three main findings. First, even with a correctly specified model, always-on spending leaves total ROI poorly recovered because spending provides little information about the response near zero, whereas mROI is recovered well; the problem is worse for channels with a weak media signal. Second, a short annual blackout recovers total ROI about as well as a much larger regional panel. Unlike adding regions, it is a scheduling choice advertisers control, although weeks with no spending can come at a cost in revenue. Third, in our reference design, the size and direction of always-on ROI bias depended on the saturation prior, while schedules with dark weeks made the estimate much less dependent on it.

The outline of the paper is as follows. Section~\ref{sec:model} presents the Bayesian MMM, its prior specification, and the definitions of total and marginal ROI. Section~\ref{sec:design} describes the simulation study, including the data-generating process and experimental scenarios. Section~\ref{sec:results} reports the results, and Section~\ref{sec:discussion} discusses their practical implications for marketing analytics and the study's limitations. Section~\ref{sec:conclusion} concludes the paper.

\section{Bayesian marketing mix model and return estimands}\label{sec:model}
\subsection{Response model}\label{sec:response}

\begin{figure}[H]
\centering
\begin{tikzpicture}[
  box/.style={draw=black, rounded corners=2pt, minimum width=2.65cm,
              minimum height=1.05cm, align=center, font=\small, inner sep=3pt},
  media/.style={box, fill=black!12},
  arr/.style={-{Stealth[length=2mm]}, thin}]
\node[box] (spend) {Spend\\ $x_{g,m,t}$};
\node[media, right=0.52cm of spend] (ad) {Adstock\\ $x^*_{g,m,t}$ (Eq.~\ref{eq:adstock})};
\node[media, right=0.52cm of ad] (sat) {Saturation\\ $f(x^*_{g,m,t};K_m)$ (Eq.~\ref{eq:saturation})};
\node[media, right=0.52cm of sat] (amp) {Amplitude\\ $\beta_m f(\cdot)$};
\node[box, below=1.42cm of sat] (rev) {Revenue\\ $y_{g,t}$};
\node[box, left=1.10cm of rev] (base) {Baseline\\ $\beta_{0,g}+h(t)$};
\node[box, right=1.10cm of rev] (noise) {Noise\\ $\varepsilon_{g,t}$};
\draw[arr] (spend) -- (ad);
\draw[arr] (ad) -- (sat);
\draw[arr] (sat) -- (amp);
\draw[arr] (amp.south) -- ++(0,-0.57) coordinate (ampturn)
          -- node[above, font=\footnotesize] {$\sum_m$} (ampturn -| rev.north)
          -- (rev.north);
\draw[arr] (base) -- (rev);
\draw[arr] (noise) -- (rev);
\end{tikzpicture}
\caption{Structure of the response model in Eq.~\eqref{eq:outcome}. Each channel's weekly spend passes through adstock, saturation and an amplitude (shaded); channel contributions are summed and added to the baseline and noise to give revenue. Optional controls in Eq.~\eqref{eq:outcome} are omitted for clarity.}
\label{fig:model-flow}
\end{figure}
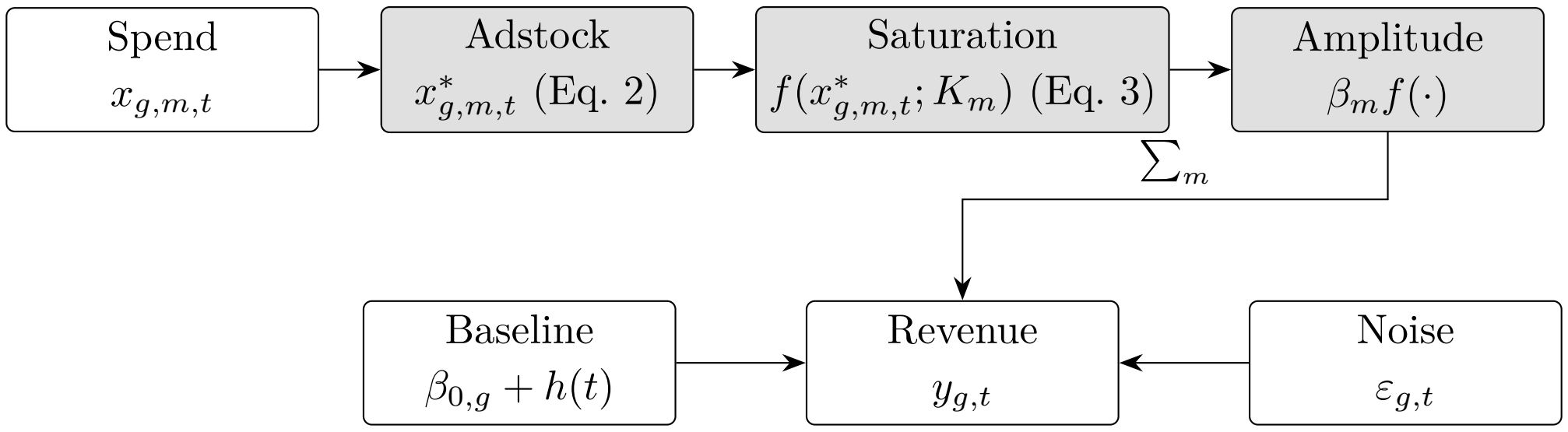

Let $y_{g,t}$ denote the observed revenue in region $g=1,\ldots,G$ and week $t=1,\ldots,T$, and let $x_{g,m,t}$ denote the corresponding expenditure on advertising channel $m=1,\ldots,M$. Figure~\ref{fig:model-flow} shows how a typical MMM builds revenue from spending.

\begin{samepage}
\noindent Formally, the reference model in our simulations, which we call the common-effect model, is
\begin{equation}\label{eq:outcome}
 y_{g,t}=\beta_{0,g}+h(t)+\sum_{m=1}^{M}\beta_m f(x^*_{g,m,t};K_m)+\sum_{c=1}^{C}\gamma_c z_{g,c,t}+\varepsilon_{g,t},\qquad \varepsilon_{g,t}\sim\Normal(0,\sigma^2).
\end{equation}
\end{samepage}
Here $\beta_{0,g}\sim\Normal(\mu_0,\tau_0^2)$ is the regional baseline, the revenue expected without advertising (often called organic revenue), modeled as a random intercept; $h(t)$ is a common temporal component (a linear trend $\delta t$ in our simulations); $z_{g,c,t}$ are optional controls, with coefficients $\gamma_c$ for $c=1,\ldots,C$; and $\varepsilon_{g,t}$ is a mean-zero residual with variance $\sigma^2$. Each channel's contribution $\beta_m f(x^*_{g,m,t};K_m)$ follows the three steps above: $x^*_{g,m,t}$ is adstock-adjusted exposure, which carries part of past spending into the current week (Eq.~\eqref{eq:adstock}); $f$ is a saturation function with values between zero and one, reflecting diminishing returns (Eq.~\eqref{eq:saturation}); and the amplitude $\beta_m$ converts it into revenue, so $\beta_m$ is the most the channel can contribute in a week. The half-saturation point $K_m$ controls the shape of the response. All media parameters are shared across regions; only baseline levels vary. The model is thus a restricted version of the geo-level hierarchical model of \citet{sun2017geo}, which allows media effects to vary by region. Our specification separates the role of spending patterns and panel size from regional differences in media responsiveness; we relax it in Section~\ref{sec:factors} with a model that allows region-specific media effects.

\noindent\textit{Carryover.} Adstock follows a normalized geometric transformation with decay rate $\alpha_m$ and eight weekly weights (lags 0--7):
\begin{equation}\label{eq:adstock}
 x^*_{g,m,t}=\sum_{\ell=0}^{L-1}w_\ell(\alpha_m)x_{g,m,t-\ell},\qquad
 w_\ell(\alpha_m)=\frac{\alpha_m^\ell}{\sum_{j=0}^{L-1}\alpha_m^j},\qquad L=8,\quad 0\leq\alpha_m<1.
\end{equation}
Because the weights sum to one, adstock-adjusted exposure is a weighted average of current and recent spending: it stays on the scale of weekly spending rather than increasing with carryover. For example, a constant weekly spend of 300 gives an adstock-adjusted exposure of 300, the average of eight equal values. A week with $x_{g,m,t}=0$ can still have $x^*_{g,m,t}>0$ when advertising from previous weeks persists.

\begin{figure}[H]
\centering
\includegraphics[width=0.88\linewidth]{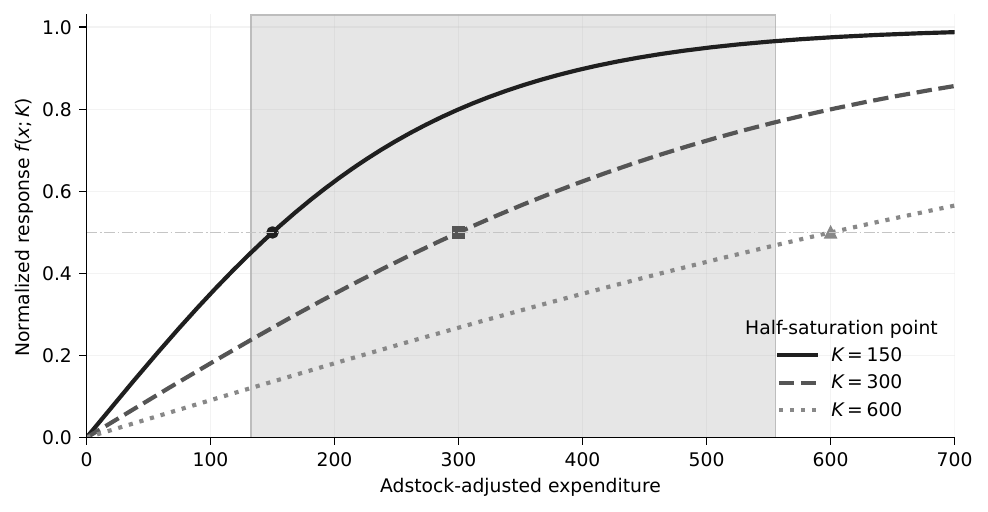}
\caption{Logistic saturation curves for three half-saturation points ($K=150$, 300 and 600). Smaller $K$ implies stronger saturation over the same exposure range. The shaded range (133--555 spending units) covers the 5th--95th percentiles of true adstock-adjusted always-on exposure in the reference simulation design (10 regions, 104 weeks; 100 datasets). Curves are illustrative, not fitted estimates.}
\label{fig:saturation-curves}
\end{figure}

\noindent\textit{Saturation.} Rather than the Hill-type response function used by \citet{jin2017bayesian} and \citet{sun2017geo}, we use the logistic saturation form from PyMC-Marketing:
\begin{equation}\label{eq:saturation}
 f(x;K_m)=\tanh\left(\frac{\log 3}{2K_m}x\right).
\end{equation}
This function is increasing and concave for nonnegative $x$, satisfies $f(0;K_m)=0$ and $f(K_m;K_m)=1/2$, and approaches one as $x$ increases. Thus, $K_m$ is the exposure at which a channel reaches half its maximum effect: below $K_m$, extra spending still adds substantially; above it, returns diminish quickly and the channel approaches saturation. Accordingly, $\beta_m$ is the channel-specific asymptotic incremental response. Figure~\ref{fig:saturation-curves} shows the curves for three values of $K_m$ (150, 300 and 600) used later in the simulations: over typical spending (shaded), the $K_m=150$ curve is already flattening, whereas the $K_m=600$ curve is nearly a straight line. When the observed range reveals little curvature, baseline and media amplitude can offset changes in saturation, leaving the response between zero and the lowest observed exposure poorly constrained.

\subsection{Scaling and prior specification}\label{sec:scaling}

Following PyMC-Marketing's default preprocessing, estimation divides each channel's spending and the outcome by their observed maxima \citep{Dean2026}, a scaling also used in earlier Bayesian MMMs \citep{wang2017hierarchical}. The parameters, and hence their priors, are then expressed relative to these maxima rather than in spending or revenue units.\footnote{The default scaling was checked in PyMC-Marketing 0.18.2 (versioned source: \url{https://github.com/pymc-labs/pymc-marketing/tree/0.18.2}); see also \citet{pymcmarketing2026}.}

Formally, let $x_{m,\max}=\max_{g,t}x_{g,m,t}$ and $y_{\max}=\max_{g,t}y_{g,t}$. PyMC-Marketing parameterizes logistic saturation on scaled exposure $\widetilde{x}=x/x_{m,\max}$ with rate $\widetilde\lambda_m$.\footnote{On scaled exposure $\widetilde{x}=x/x_{m,\max}$, $f(\widetilde{x})=(1-e^{-\widetilde\lambda_m \widetilde{x}})/(1+e^{-\widetilde\lambda_m \widetilde{x}})=\tanh(\widetilde\lambda_m \widetilde{x}/2)$. See the \texttt{logistic\_saturation} function in \texttt{pymc\_marketing.mmm.transformers} in the versioned repository.} Comparing this function with Eq.~\eqref{eq:saturation} gives the half-saturation point in original spending units:
\begin{equation}\label{eq:scale}
K_m = \frac{(\log 3)\, x_{m,\max}}{\widetilde\lambda_m}.
\end{equation}
Because $K_m$ depends on $x_{m,\max}$, a fixed prior on $\widetilde\lambda_m$ implies a prior on $K_m$ that changes with the observed maximum spend (Section~\ref{sec:factors}).

For carryover and logistic saturation, we use the default priors of PyMC-Marketing 0.18.2:
\begin{equation*}
 \alpha_m\sim\operatorname{Beta}(1,3),\qquad
 \widetilde\lambda_m\sim\operatorname{Gamma}(3,1),
\end{equation*}
where the gamma distribution is parameterized by shape and rate. In the common-effect model, the positive media amplitude follows
\begin{equation*}
 \widetilde\beta_m=\beta_m/y_{\max}\sim\operatorname{HalfNormal}(0,2^2),
\end{equation*}
where $\operatorname{HalfNormal}(0,s^2)$ denotes a $\Normal(0,s^2)$ distribution truncated to nonnegative values.

These default priors, functional forms and max scaling are unchanged in PyMC-Marketing 1.5.0, the latest release at the time of writing. We give each channel its own adstock, saturation and amplitude parameters, shared across regions. Table~\ref{tab:otherpriors} summarizes the priors for the common-effect model. The media-amplitude priors of the regional-effect model and the alternative saturation priors used in the sensitivity analysis are specified in Section~\ref{sec:design}.

\begin{table}[htbp]
\centering\footnotesize
\caption{Prior distributions for the common-effect model. ``Default'' rows use PyMC-Marketing 0.18.2 distributions, with dimensions specified in the provenance column; ``Selected'' denotes researcher-specified priors. Unless stated otherwise, priors are defined on the scaled outcome or expenditure scale.}\label{tab:otherpriors}
\begin{tabularx}{\textwidth}{@{}>{\raggedright\arraybackslash}p{0.22\textwidth}>{\raggedright\arraybackslash}p{0.15\textwidth}>{\raggedright\arraybackslash}p{0.19\textwidth}>{\raggedright\arraybackslash}X@{}}\toprule
Parameter & Prior & Provenance & Rationale\\\midrule
Adstock decay $\alpha_m$ & $\operatorname{Beta}(1,3)$ & Default (per channel) & Short-carryover preference; separate decay for each channel.\\
Scaled saturation rate $\widetilde\lambda_m$ & $\operatorname{Gamma}(3,1)$ & Default (per channel) & Studied as the default; its implied prior on $K_m$ depends on maximum spend (Eq.~\ref{eq:scale}).\\
Media amplitude $\widetilde\beta_m$ & $\operatorname{HalfNormal}(0,2^2)$ & Default (per channel) & Constrains media effects to be nonnegative.\\
Residual SD $\widetilde\sigma$ & $\operatorname{HalfNormal}(0,2^2)$ & Default family (shared) & One SD across regions; library default has one per region.\\
Linear trend & $\Normal(0,2^2)$ & Default family (shared) & One coefficient for $h(t)=\delta t$; library default is region-specific.\\
Mean regional intercept $\widetilde\mu_0$ & $\Normal(0,2^2)$ & Default family (random-intercept mean) & Library default: independent $\Normal(0,2^2)$ intercepts per region; here this prior governs their partially pooled mean.\\
Between-region intercept SD $\widetilde\tau_0$ & $\operatorname{HalfNormal}(0,1^2)$ & Selected & Regularizes the variation in intercepts across regions.\\\bottomrule
\end{tabularx}
\end{table}

We use the library's default prior families for the media parameters as a transparent benchmark, rather than priors tailored to the known generating values; none of the priors we selected was tuned to improve recovery. In applications, priors are usually elicited from business knowledge or calibrated with experiments; our results show that when spending never approaches zero, total ROI depends heavily on the saturation prior, so its elicitation matters (Section~\ref{sec:priorsensitivity}). Our modeling choices concern the panel structure: regional intercepts are partially pooled, whereas the trend and residual variance are shared across regions to match the simulation design. Because the outcome is scaled to lie between zero and one, priors with scale 1 or 2 on the intercepts, trend and residual SD are weakly informative. Half-normal priors constrain scale parameters to be nonnegative and regularize between-region variation \citep{gelman2006prior,sun2017geo}, although their influence can matter when there are few regions \citep{gelman2006prior,ariyo2022model}.

\subsection{Total and marginal ROI}

The model-implied incremental revenue contribution of channel $m$ in region $g$, week $t$, is
\begin{equation}\label{eq:contribution}
 c_{g,m,t}=\beta_m f(x^*_{g,m,t};K_m).
\end{equation}
Because a channel contributes nothing when its exposure is zero, $c_{g,m,t}$ equals expected revenue with observed spending minus expected revenue if channel $m$ spent nothing in any week, holding other components fixed. Total ROI therefore depends on how the response rises from zero to the observed spending levels, a range an always-on channel never observes.

Adapting \citet{jin2017bayesian}, we define \emph{revenue-based} ROI over the observed panel as
\begin{equation}\label{eq:roi}
 \ROI_m=\frac{\sum_{g,t}c_{g,m,t}}{\sum_{g,t}x_{g,m,t}}.
\end{equation}
This corresponds to what \citet{jin2017bayesian} call ROAS; it is revenue-based, not net of costs. Region-specific ROI is defined analogously, replacing $\beta_m$ with region-specific amplitudes $\beta_{g,m}$ in Eq.~\eqref{eq:contribution} for the model that allows regional media effects (Section~\ref{sec:factors}).

Adapting the proportional-spend perturbation of \citet{jin2017bayesian}, we calculate mROI by increasing a channel's entire spending schedule by 1\% and recomputing adstock and saturation, with other model components fixed:
\begin{equation}\label{eq:mroi}
 \mROI_m=\frac{\sum_{g,t}\{c_{g,m,t}(1.01\,\mathbf{x}_m)-c_{g,m,t}(\mathbf{x}_m)\}}{0.01\sum_{g,t}x_{g,m,t}}.
\end{equation}
Here $\mathbf{x}_m$ denotes the full expenditure history entering Eq.~\eqref{eq:adstock}. We compute both estimands for every posterior draw and the known generating parameters. Unlike \citet{jin2017bayesian}, we exclude post-panel carryover from both true and estimated returns, so this common truncation does not bias recovery of the defined panel estimand. Total ROI measures contribution relative to zero advertising, whereas mROI approximates the local slope around the realized spending schedule. For example, a channel can have a high total ROI because early spending was very effective, yet a low mROI because it already operates near saturation. Total ROI answers whether past spending paid off; mROI answers where the next dollar should go.

\section{Simulation design}\label{sec:design}
\subsection{Data-generating process}

Data are generated from the common-effect model \eqref{eq:outcome} with known parameter values and then fitted with the priors in Table~\ref{tab:otherpriors}. Each simulated dataset contains three advertising channels. The reference panel comprises 10 regions observed over 104 weeks, representing two years of weekly data, a common MMM observation horizon. We generate regional revenue as
\begin{equation}\label{eq:dgp}
 y_{g,t}=\beta_{0,g}+\delta t+\sum_{m=1}^{3}\beta_m f(x^*_{g,m,t};K_m)+\varepsilon_{g,t},
\end{equation}
where the true regional baselines are drawn as $\beta_{0,g}\sim\Normal(5000,500^2)$, the trend is $\delta=10$ per week, and the noise is $\varepsilon_{g,t}\sim\Normal(0,500^2)$.

Unless stated otherwise, all three channels have $\beta_m=1{,}500$, $K_m=300$ and $\alpha_m=0.3$. The data omit seasonal demand, observed controls and spending that responds to demand, and media effects are common to all regions. The fitted model therefore matches the data-generating process, and the setting is favorable for recovery: the noise is relatively low and each channel accounts for a sizeable share of revenue, roughly 5--24\% depending on its parameters. Recovery problems found here are therefore likely to be larger in real applications.

Always-on expenditure follows an autocorrelated AR(1) process, as in \citet{dew2024broken}. Here it is specified on the log scale, stationary, and generated independently by channel and region:
\begin{equation}\label{eq:spend}
\begin{aligned}
 x_{g,m,t}&=\ell_{g,m}\exp\{v_{g,m,t}-s^2/2\},\\
 v_{g,m,t}&=\phi v_{g,m,t-1}+\eta_{g,m,t},\quad
 \eta_{g,m,t}\sim\Normal\{0,s^2(1-\phi^2)\},
\end{aligned}
\end{equation}
where $\ell_{g,m}$ is the mean weekly spend level for region $g$ and channel $m$, $v_{g,m,t}$ is the log-scale deviation from that level, $\eta_{g,m,t}$ is its innovation, and $\phi$ is the weekly persistence; the term $-s^2/2$ makes $\ell_{g,m}$ the mean of spending. We set $v_{g,m,1}\sim\Normal(0,s^2)$, $\phi=0.7$, $s^2=\log(1+0.5^2)$, and $\ell_{g,m}=300\omega_{g,m}$ with $\omega_{g,m}\sim\operatorname{Uniform}(0.9,1.1)$. Generating spending on the log scale keeps it positive and right-skewed; $\phi$ and $s^2$ give weekly persistence and a marginal coefficient of variation of 0.5. Spending is independent of outcome shocks, so estimation bias cannot arise from advertisers responding to unobserved demand (cf. \citealp{heusch2026endogenous}).

Some simulation studies set the true half-saturation point relative to the simulated spend, on a 0--1 scale \citep{jin2017bayesian} or as a ratio of its range \citep{dew2024broken}. Here, as in \citet{sun2017geo} and \citet{wong2026interactions}, $K_m$ is fixed in spending units. The true saturation curve is therefore the same across replications, spending schedules and panel sizes, so differences in recovery cannot come from a changing truth; only the true value of the scaled rate $\widetilde\lambda_m$, the parameter estimated on scaled data, changes with the sample maximum ($\widetilde\lambda_m = (\log 3)\,x_{m,\max}/K_m$; Eq.~\eqref{eq:scale}). True ROI and mROI are computed for each dataset from its realized expenditure, so they vary modestly across replications.

\subsection{Experimental factors and expenditure schedules}\label{sec:factors}

We generate 100 datasets per main configuration, each from its own random seed. Table~\ref{tab:design} summarizes the experimental factors and levels. Scenarios~1--3 vary the response itself (saturation, carryover and media signal strength), Scenario~4 varies the timing of a fixed budget, Scenario~5 varies the panel dimensions and aggregates regions into a national series, and Scenario~6 introduces regional differences in media effects. Scenario~7 refits existing datasets under alternative saturation priors rather than generating new data.

\begin{table}[htbp]
\centering\footnotesize
\caption{Simulation scenarios and experimental factors. In Scenarios 1--3, the three listed levels are assigned to the three channels within each dataset; Scenario 4 assigns one schedule per channel. Other parameters remain at their reference values unless specified.}\label{tab:design}
\begin{tabularx}{\textwidth}{@{}>{\raggedright\arraybackslash}p{0.23\textwidth}>{\raggedright\arraybackslash}p{0.25\textwidth}>{\raggedright\arraybackslash}X@{}}\toprule
Scenario & Varied factor & Levels or designs\\\midrule
1. Saturation & Half-saturation $K_m$ & 150, 300, 600\\
2. Carryover & Decay $\alpha_m$ & 0, 0.3, 0.6\\
3. Media signal & Amplitude $\beta_m$ & 750, 1{,}500, 3{,}000 ($K_m=150$)\\
4. Spending schedules & Fixed-budget timing & Always on; annual 4-week blackout; two-on/two-off pulse ($K_m=150$)\\
5a. Geographic size & Regions ($T=104$) & 10, 15, 30\\
5b. Temporal size & Weeks ($G=10$) & 52, 104, 156\\
5c. National aggregate & Regional series summed & One series, 104 weeks, from 10 regions\\
6. Regional heterogeneity & Fitted model (true effects vary by region) & Common-effect, regional-effect\\
7. Saturation prior & Prior in spending units (Table~\ref{tab:scenario7priors}) & Spending-unit: $10\times52$, $10\times104$, $10\times156$, $30\times104$; wider and low-centered: $10\times104$\\\bottomrule
\end{tabularx}
\end{table}

\paragraph{Saturation, carryover, and media signal.} Scenario 1 sets $K_m$ at half, equal to, and twice the average weekly spend per region and channel (approximately 300 spending units): $K_m=150$, 300, and 600; smaller values produce stronger saturation over the observed expenditure range. Scenario 2 varies the adstock decay $\alpha_m$ at $K_m=300$. Scenario 3 varies the media amplitude $\beta_m$ at $K_m=150$, holding the residual noise level fixed, and therefore changes signal strength rather than the normalized response-curve shape.

\begin{figure}[!t]
\centering
\includegraphics[width=.92\linewidth,height=.60\textheight,keepaspectratio]{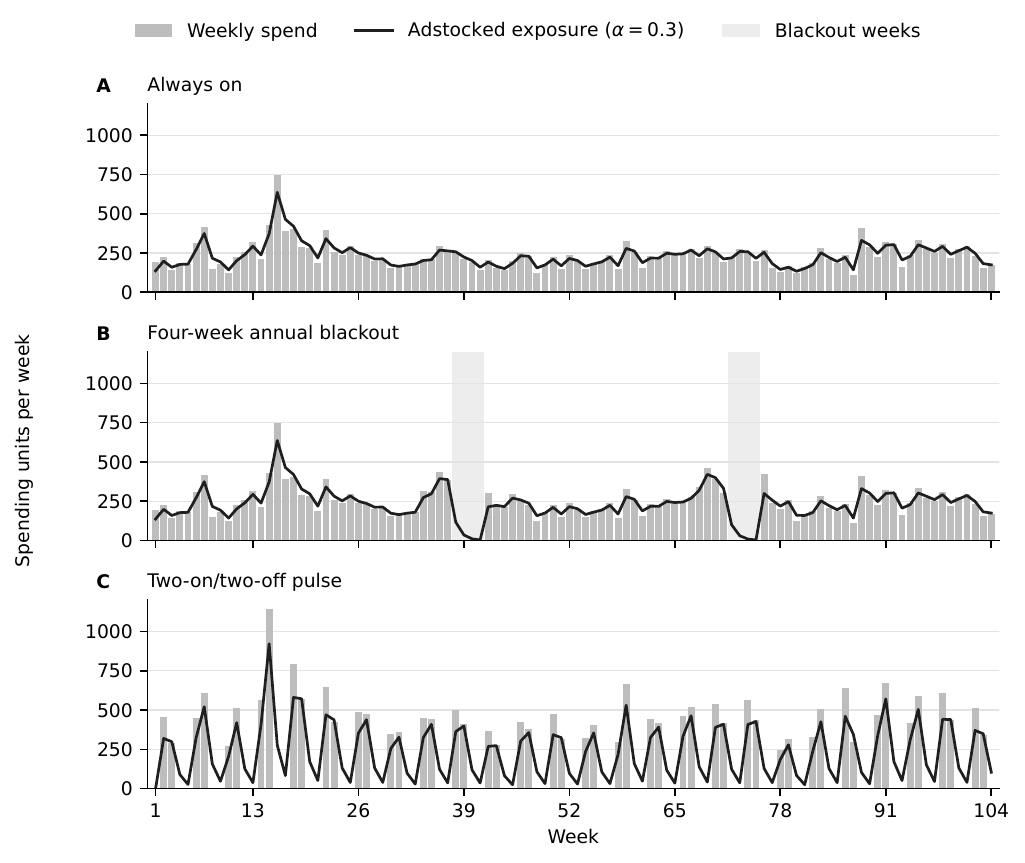}
\caption{The three spending schedules of Scenario~4, illustrated for one region and channel over 104 weeks (seed~1). (A) Always on: the original weekly spending series. (B) Four-week annual blackout: spending in weeks 38--41 and 72--75 is set to zero and reallocated to the surrounding weeks. (C) Two-on/two-off pulse: each four-week block's spending is concentrated into two active weeks. Bars show weekly spending, and lines show adstocked exposure (normalized geometric adstock, $\alpha=0.3$, eight lags). All three schedules have the same total spending (24,359 spending units). For illustration, panels B and C apply the blackout and the pulse to the series in panel A; in the simulations, each of the three channels has its own independently generated spending series, to which its schedule is applied.}
\label{fig:spending-schedules}
\end{figure}

\paragraph{Budget-preserving spending schedules.} Scenario 4 uses $K_m=150$ and $\alpha_m=0.3$ for all three channels and assigns one schedule to each, allowing the schedules to be compared within the same simulated datasets. Each schedule starts from an always-on expenditure series generated by Eq.~\eqref{eq:spend}. The annual-blackout schedule sets four consecutive weeks in each 52-week year to zero and reallocates the removed spending proportionally over the four preceding and four following weeks, preserving the budget within the corresponding 12-week window. The pulsed schedule reallocates each four-week block's spending to two consecutive active weeks, leaving the other two weeks without expenditure. Figure~\ref{fig:spending-schedules} illustrates the three schedules for one series. Because of carryover, adstock-adjusted exposure does not drop to zero immediately when spending stops: under the blackout it falls close to zero within the four dark weeks, whereas under pulsing it only dips between active weeks and rarely reaches zero. Thus, dark weeks account for approximately 7.7\% of the blackout schedule and 50\% of the pulsed schedule. For each dataset, blackout timing is randomized by year, and the pulse's active-week position is drawn once and repeated across all four-week blocks. For a given channel, the dark weeks fall in the same calendar weeks in every region; the blackout and pulsed channels have independent timing. Total spending is preserved within each region and channel, so the schedules differ in temporal allocation rather than total expenditure.

\FloatBarrier

\paragraph{Panel dimensions and aggregation.} Scenario 5 retains the design of Scenario 4, with one spending schedule per channel ($K_m = 150$, $\alpha_m = 0.3$), and varies the panel in three ways. Scenario~5a varies the number of regions (10, 15 or 30 over 104 weeks), and Scenario~5b varies the length of the series (52, 104 or 156 weeks in 10 regions). These panels follow the same spending and outcome data-generating processes but are generated independently across sizes. To compare adding regions with adding weeks at equal data volume, 15 regions over 104 weeks are compared with 10 regions over 156 weeks, each with 1,560 region-week observations, using a prespecified $\pm3$-point equivalence margin (Appendix~\ref{app:design}); for this comparison only, we used 200 datasets per panel to improve precision. Scenario~5c sums each 10-region, 104-week dataset of Scenario~4 across regions into a single national series. Aggregation preserves the true ROI and mROI, because incremental revenue and spending add across regions. Saturation does not aggregate this way: the sum of regional logistic curves is not a logistic curve in national spending, so national $K_m$ has no exact true value (Appendix~\ref{app:design}).

\paragraph{Regional-effect model (robustness).} Scenario~6 generates data in which media effects differ across regions and fits both the common-effect model and a regional-effect model. In the generating process, the amplitudes are $\beta_{g,m}=\beta_m\exp(\tau_m\zeta_{g,m}-\tau_m^2/2)$, with $\tau_m=0.3$ and $\zeta_{g,m}\sim\Normal(0,1)$; the mean correction keeps the average amplitude across regions equal to $\beta_m$. The fitted regional-effect model estimates these amplitudes with a log-normal, partially pooled hierarchy on the scaled-outcome scale, in which $\mu_m$ and $\tau_m$ are unknown:
\begin{equation}\label{eq:mediahierarchy}
\begin{aligned}
 \log\widetilde\beta_{g,m}&=\mu_m+\tau_m u_{g,m},\qquad u_{g,m}\overset{\mathrm{iid}}{\sim}\Normal(0,1),\\
 \mu_m&\sim\Normal(\log 0.1,1.5^2),\qquad \tau_m\sim\operatorname{HalfNormal}(0,0.5^2),
\end{aligned}
\end{equation}
where $\widetilde\beta_{g,m}=\beta_{g,m}/y_{\max}$. Adstock and saturation remain common to all regions. Further details of the generating process, priors and non-centered sampling parameterization are given in Appendix~\ref{app:design}.

\paragraph{Saturation-prior sensitivity.} Under PyMC-Marketing's default scaling, Eq.~\eqref{eq:scale} gives $K_m=(\log 3)x_{m,\max}/\widetilde\lambda_m$. A fixed prior on the scaled rate $\widetilde\lambda_m$ therefore induces a prior on $K_m$ that changes with the observed maximum expenditure. Concentrating a fixed budget or enlarging a panel can increase $x_{m,\max}$, shifting the implied prior in spending units even though the true saturation curve is unchanged. We remove this dependence with a gamma prior whose rate is inversely proportional to the sample maximum:
\begin{equation}\label{eq:spendingprior}
 \widetilde\lambda_m\sim\operatorname{Gamma}\!\left(a,\,r\frac{x_{\mathrm{ref}}}{x_{m,\max}}\right).
\end{equation}
In shape--rate notation, because the gamma rate is the inverse of its scale, this gives $\widetilde\lambda_m/x_{m,\max}\sim\operatorname{Gamma}(a,r\,x_{\mathrm{ref}})$, which does not depend on $x_{m,\max}$. By Eq.~\eqref{eq:scale}, the implied prior is then $K_m\sim\operatorname{Inverse\mbox{-}Gamma}\!\left(a,(\log 3)r\,x_{\mathrm{ref}}\right)$, the same across datasets regardless of spending pattern or panel size, whereas under the default prior $K_m\sim\operatorname{Inverse\mbox{-}Gamma}\!\left(3,(\log 3)x_{m,\max}\right)$, whose scale grows with the observed maximum. The constant $x_{\mathrm{ref}}$ fixes the location of this prior in spending units.

Scenario~7 uses this prior for two purposes. First, it tests whether the advantages of dark weeks and larger panels reflect information in the data or an artifact of the default prior, which shifts with $x_{m,\max}$ across spending schedules and panel sizes. For this, the spending-unit prior sets $(a,r)=(3,1)$ and $x_{\mathrm{ref}}=1{,}183$, the median maximum expenditure of the always-on channel in the 10-region, 104-week datasets, so that it equals the default's implied prior for a dataset at this median; it is not based on the true $K_m$. Because this prior is identical across schedules and panels, we apply it to the reference panel and the 52-week, 156-week and 30-region variants.

Second, Scenario~7 tests sensitivity to the prior's spread and location in the reference panel. The default and spending-unit priors are both centered well above the true $K_m=150$ (median 486). A wider prior, $(a,r)=(1.5,0.442)$, keeps that median with a wider spread, and a low-centered prior, $(3,0.0953)$, places the median below the truth (46). Table~\ref{tab:scenario7priors} summarizes the four priors. The true $K_m=150$ lies at the 0.8th percentile of the default and spending-unit priors in the reference panel, the 5.4th percentile of the wider prior, and near the 95th percentile of the low-centered prior. Comparing the spending-unit and wider priors therefore isolates the effect of prior spread, while comparing the spending-unit and low-centered priors addresses prior location. All comparisons use the same datasets as the corresponding default-prior runs, with all other priors unchanged. Prior predictive checks (Appendix~\ref{app:diagnostics}) show that the default, spending-unit and wider priors expect ROI several times the true value, so none favors low returns. Their 90\% prior intervals, from about 1 to 60 or more, contain any plausible ROI, so such a check would not flag them. Under the low-centered prior, by contrast, the true ROI falls just below the lower limit of the 90\% prior interval, at about the 4th percentile.

\begin{table}[htbp]
\centering\footnotesize
\caption{Saturation priors compared in Scenario~7. The spending-unit priors follow Eq.~\eqref{eq:spendingprior} with the shape $a$ and rate multiplier $r$ shown. Medians and 90\% intervals for $K_m$ are in spending units and follow from the implied inverse-gamma prior; under the default prior they depend on the observed maximum spending and are shown for the reference panel. Panels are given as regions $\times$ weeks; ``reference'' denotes $10\times104$.}
\label{tab:scenario7priors}
\renewcommand{\arraystretch}{1.12}
\begin{tabularx}{\linewidth}{@{}>{\raggedright\arraybackslash}p{0.15\linewidth}>{\raggedright\arraybackslash}p{0.18\linewidth}>{\raggedright\arraybackslash}p{0.205\linewidth}>{\raggedright\arraybackslash}X@{}}
\toprule
Prior & Parameter setting & Median $K_m$ (90\% int.) & Panels fitted \\
\midrule
Default & $\widetilde\lambda_m\sim\operatorname{Gamma}(3,1)$ & 486 (206--1,589) & All \\
Spending-unit & $a=3$, $r=1$ & 486 (206--1,589) & $10\times52$, $10\times104$, $10\times156$, $30\times104$ \\
Wider & $a=1.5$, $r=0.442$ & 486 (147--3,267) & Reference \\
Low-centered & $a=3$, $r=0.0953$ & 46 (20--151) & Reference \\
\bottomrule
\end{tabularx}
\end{table}

\subsection{Estimation, computation, and performance measures}\label{sec:estimation}

Models are estimated with the multidimensional MMM implementation of PyMC-Marketing 0.18.2\footnote{A refit of 20 spending-schedule datasets with PyMC-Marketing 1.5.0, with the same priors, sampler settings and seeds, reproduced the ROI and mROI results within Monte Carlo error.} \citep{Dean2026}, built on PyMC 5.28 \citep{abrilpla2023pymc}. No predictive holdout is used, because the objective is to recover known return estimands, not to forecast.

Inference uses the No-U-Turn sampler \citep{hoffman2014nuts} with the NumPyro backend \citep{phan2019numpyro}: four chains of 1,000 tuning and 1,000 retained draws, with target acceptance 0.9 (0.99 for national fits, which are harder to sample). We monitor rank-normalized $\widehat R$, bulk and tail effective sample size (ESS), divergent transitions and the Bayesian fraction of missing information (BFMI) \citep{vehtari2021rank,betancourt2017conceptual}. To exclude clear sampling failures across thousands of fits, a regional fit is retained if $\widehat R\le1.05$, fewer than 0.1\% of transitions diverge, and BFMI $\geq0.3$; failing regional fits are refitted once at target acceptance 0.95 and excluded if they still fail. This screen is deliberately less strict than the commonly recommended $\widehat R\le1.01$, which is exceeded mainly by the slowly mixing regional intercepts, nuisance parameters here. Applying $\widehat R\le1.01$ and a tail-ESS threshold of 400 to every reported quantity changes no ROI or mROI result by more than 1.8 Monte Carlo standard errors. Appendix~\ref{app:diagnostics} gives the full diagnostics, including the rules for national fits.

Adapting \citet{morris2019simulation}, for each scalar estimand $\theta$ with true value $\theta_r$ and posterior point estimate $\widehat\theta_r$ in dataset $r=1,\ldots,R$, we report mean relative bias
\begin{equation*}
 \RB(\theta)=\frac1R\sum_{r=1}^{R}\frac{\widehat\theta_r-\theta_r}{\theta_r},
\end{equation*}
the relative root mean squared error, the empirical coverage of nominal 95\% credible intervals, and the mean width of those intervals as a percentage of the true value. ROI, mROI and $\alpha_m$ use posterior means as point estimates, whereas the right-skewed $K_m$ and $\beta_m$ use posterior medians. When the true value is zero, as for $\alpha_m=0$, we report absolute bias rather than relative bias. Monte Carlo standard errors (MCSEs) quantify simulation uncertainty \citep{morris2019simulation}; we report them for bias.

\section{Results}\label{sec:results}

Unless otherwise indicated, results use 100 datasets per configuration. All regional fits in Scenarios~1--5 and 7 were retained, as were 99 of 100 regional-effect fits in Scenario~6 and 95 of 100 national fits (Appendix~\ref{app:diagnostics}). Tables~\ref{tab:main} and \ref{tab:panels} summarize total and marginal ROI, and Table~\ref{tab:parameters} the recovery of the response parameters. Bias MCSEs are shown in the tables; coverage MCSEs, not shown, are about 2 percentage points near the nominal 95\% and at most 5 points.

\begin{table}[H]
\centering\footnotesize
\begin{threeparttable}
\caption{ROI and mROI recovery across saturation, carryover, signal-strength, and spending-schedule scenarios (10 regions, 104 weeks). \% Bias and RMSE are percentages of the true value; Width is mean 95\% credible-interval width as a percentage of the true value.}\label{tab:main}
\setlength{\tabcolsep}{3.2pt}
\begin{tabular}{@{}llrrrrrrrrr@{}}\toprule
& & \multicolumn{5}{c}{ROI} & \multicolumn{4}{c}{mROI}\\
\cmidrule(lr){3-7}\cmidrule(l){8-11}
Scenario & Level & True & \% Bias (MCSE) & RMSE & Cov. & Width & \% Bias (MCSE) & RMSE & Cov. & Width\\\midrule
\multicolumn{11}{@{}l}{\emph{1. Saturation}}\\
& $K=150$ &3.71&$-9.5$ (1.6)&18.3&0.83&52&$-2.0$ (0.8)&8.2&0.93&29\\
& $K=300$ &2.38&$-4.6$ (1.1)&11.8&0.94&45&$-0.5$ (0.7)&7.3&0.96&29\\
& $K=600$ &1.31&$-1.7$ (1.1)&10.9&0.98&54&$-2.7$ (1.0)&10.1&0.97&42\\
\addlinespace
\multicolumn{11}{@{}l}{\emph{2. Carryover}}\\
& $\alpha=0$ &2.37&$-3.5$ (1.2)&12.4&0.88&41&$+0.4$ (0.7)&7.3&0.91&26\\
& $\alpha=0.3$ &2.38&$-4.7$ (1.1)&11.8&0.94&45&$-0.6$ (0.7)&7.5&0.94&29\\
& $\alpha=0.6$ &2.39&$-9.8$ (1.1)&14.4&0.87&46&$-3.5$ (0.8)&8.7&0.92&31\\
\addlinespace
\multicolumn{11}{@{}l}{\emph{3. Media signal, $K=150$}}\\
& $\beta=750$ &1.85&$-26.8$ (1.9)&33.1&0.71&79&$-1.3$ (1.5)&14.9&0.97&59\\
& $\beta=1{,}500$ &3.71&$-9.3$ (1.6)&18.1&0.83&53&$-1.8$ (0.8)&8.2&0.92&29\\
& $\beta=3{,}000$ &7.42&$-3.4$ (0.7)&8.0&0.93&28&$-0.7$ (0.3)&3.4&0.98&15\\
\addlinespace
\multicolumn{11}{@{}l}{\emph{4. Spending schedule, $K=150$}}\\
& Always on &3.71&$-9.7$ (1.5)&18.1&0.82&52&$-2.0$ (0.8)&8.4&0.90&29\\
& Blackout &3.57&$-3.6$ (0.7)&7.4&0.90&26&$+2.1$ (0.7)&6.8&0.95&27\\
& Pulse &3.09&$-2.6$ (0.6)&6.5&0.96&24&$+1.7$ (0.8)&8.3&0.98&35\\\bottomrule
\end{tabular}
\begin{tablenotes}[flushleft]\footnotesize
\item[] Values in parentheses are MCSEs across datasets. RMSE is relative root mean squared error (\%). ``Cov.'' is the empirical coverage of nominal 95\% posterior credible intervals. ``True'' is the mean true revenue-based ROI across datasets.
\end{tablenotes}
\end{threeparttable}
\end{table}

\begin{table}[t]
\centering\footnotesize
\begin{threeparttable}
\caption{Recovery of the saturation, carryover and amplitude parameters across saturation, carryover, signal-strength and spending-schedule scenarios (10 regions, 104 weeks). \% Bias is mean relative error as a percentage of the true value, with MCSE in parentheses; Cov. is the empirical coverage of nominal 95\% posterior credible intervals.}\label{tab:parameters}
\setlength{\tabcolsep}{2.4pt}
\begin{tabular}{@{}llrrrrrr@{}}\toprule
& & \multicolumn{2}{c}{$K$} & \multicolumn{2}{c}{$\alpha$} & \multicolumn{2}{c}{$\beta$}\\
\cmidrule(lr){3-4}\cmidrule(lr){5-6}\cmidrule(l){7-8}
Scenario & Level & \% Bias (MCSE) & Cov. & \% Bias (MCSE) & Cov. & \% Bias (MCSE) & Cov.\\\midrule
\multicolumn{8}{@{}l}{\emph{1. Saturation}}\\
& $K=150$ &$+15.6$ (2.1)&0.83&$-7.5$ (2.2)&0.96&$-3.4$ (1.0)&0.93\\
& $K=300$ &$+25.3$ (3.3)&0.96&$-4.6$ (2.3)&0.95&$+13.1$ (1.8)&0.91\\
& $K=600$ &$+30.7$ (4.7)&0.97&$-14.2$ (3.2)&0.94&$+22.9$ (4.0)&0.98\\
\addlinespace
\multicolumn{8}{@{}l}{\emph{2. Carryover}}\\
& $\alpha=0$ &$+23.7$ (3.9)&0.88&$0.069$ (0.003)$^{*}$&0.00&$+12.2$ (1.9)&0.86\\
& $\alpha=0.3$ &$+25.4$ (3.4)&0.96&$-5.2$ (2.4)&0.95&$+13.0$ (1.8)&0.92\\
& $\alpha=0.6$ &$+51.7$ (5.7)&0.85&$-4.7$ (1.2)&0.87&$+24.7$ (3.2)&0.92\\
\addlinespace
\multicolumn{8}{@{}l}{\emph{3. Media signal, $K=150$}}\\
& $\beta=750$ &$+87.1$ (7.1)&0.58&$-9.7$ (3.2)&1.00&$+4.8$ (1.8)&0.99\\
& $\beta=1{,}500$ &$+15.5$ (2.1)&0.84&$-6.7$ (2.2)&0.98&$-3.3$ (0.9)&0.94\\
& $\beta=3{,}000$ &$+4.1$ (0.8)&0.94&$-3.1$ (1.2)&0.95&$-1.7$ (0.4)&0.93\\
\addlinespace
\multicolumn{8}{@{}l}{\emph{4. Spending schedule, $K=150$}}\\
& Always on &$+15.4$ (2.0)&0.82&$-7.9$ (2.1)&0.98&$-3.6$ (0.9)&0.92\\
& Blackout &$+7.1$ (0.9)&0.87&$-3.1$ (1.3)&0.98&$-0.3$ (0.5)&0.97\\
& Pulse &$+6.5$ (0.8)&0.89&$-1.0$ (0.7)&0.98&$+0.1$ (0.5)&0.96\\\bottomrule
\end{tabular}
\begin{tablenotes}[flushleft]\footnotesize
\item[] $K$ and $\beta$ use posterior medians and $\alpha$ the posterior mean. $^{*}$At $\alpha=0$, bias is absolute because relative bias is undefined, and coverage is zero because the true value lies on the boundary of the Beta prior's support, so no interval with a positive lower bound can contain it.
\end{tablenotes}
\end{threeparttable}
\end{table}

\subsection{Saturation, carryover, and signal strength}\label{sec:saturation-results}

\paragraph{Saturation.} Under the default prior, ROI bias shrinks as saturation weakens (Table~\ref{tab:main}), although this gradient largely reflects where the default prior places each true $K$ rather than saturation strength (Appendix~\ref{app:scenario1diagnostic}). With $K=150$, mean ROI bias is $-9.5\%$, and 95\% credible intervals cover the true ROI in only 83\% of datasets. At $K=600$, bias is $-1.7\%$ and coverage is 98\%. By contrast, mROI bias lies between $-2.7\%$ and $-0.5\%$ across the three levels, with coverage of 93--97\%. The half-saturation point $K$ is overestimated at all three levels (by 16\% to 31\%; Table~\ref{tab:parameters}), while $\beta$ is underestimated at $K=150$ and overestimated at $K=300$ and $K=600$. At $K=600$ the response is nearly linear over the observed range, so the data mainly constrain the slope $\beta/K$, and these errors offset in ROI (Appendix~\ref{app:compensation}). The contrast between mROI and total ROI echoes \citet{chan2017challenges} and \citet{sun2017geo}: marginal returns are informed by nearby spending levels, whereas total returns depend on extrapolation to zero spend.

\paragraph{Carryover.} Increasing carryover from $\alpha=0.3$ to $\alpha=0.6$ raises the magnitude of ROI bias from 4.7\% to 9.8\%. Longer carryover averages expenditure over more past weeks, smoothing the adstock-adjusted series: its within-region coefficient of variation falls from 0.48 at $\alpha=0$ to 0.43 at $\alpha=0.3$ and 0.37 at $\alpha=0.6$. This reduces the variation available to estimate the nonlinear response. \citet{dew2024broken} describe a related difficulty: autocorrelated, adstocked spending complicates the separation of nonlinear and time-varying effects. Carryover also slows the drop in exposure after spending stops, so the benefit of dark weeks reported in Section~\ref{sec:schedules}, simulated at $\alpha=0.3$, depends on the decay rate. The $\operatorname{Beta}(1,3)$ prior on $\alpha_m$ places $\alpha_m=0.6$ at approximately its 94th percentile, so the larger ROI bias at $\alpha=0.6$ may partly reflect prior location as well as stronger carryover. Stronger carryover also doubles the bias in $K$, from $+25.4\%$ at $\alpha=0.3$ to $+51.7\%$ at $\alpha=0.6$ (Table~\ref{tab:parameters}). At $\alpha=0$, the true value lies on the boundary of the prior's support, so no credible interval for $\alpha$ can contain it (Appendix~\ref{app:carryover}).

\paragraph{Media signal.} Signal strength produces the most pronounced change in recovery. At $K=150$, mean ROI bias decreases from $-26.8\%$ when $\beta=750$ to $-3.4\%$ when $\beta=3{,}000$, while credible-interval coverage rises from 0.71 to 0.93. The bias in $K$ falls even more sharply, from $+87.1\%$ (coverage 0.58) to $+4.1\%$ (Table~\ref{tab:parameters}). A weaker signal leaves less likelihood information about curvature and $K$, increasing the influence of the prior (Section~\ref{sec:priorsensitivity}), as in the small-sample simulations of \citet{jin2017bayesian}. The amplitude parameter itself has less than 5\% mean bias in magnitude at every signal level, and mROI bias stays within about 2\%, even when $K$ is poorly recovered. The weakest channel contributes only about 6\% of revenue, yet its ROI bias is $-26.8\%$ (coverage 0.71); a channel that looks least productive may thus be especially vulnerable to an underestimated return and premature budget cuts.

\subsection{Fixed-budget spending schedules: information versus performance}\label{sec:schedules}

Holding the total budget fixed, low-expenditure periods improve total ROI recovery (Table~\ref{tab:main}). Mean ROI bias is $-9.7\%$ under always-on spending, compared with $-3.6\%$ for a four-week annual blackout and $-2.6\%$ for two-on/two-off pulsing, reductions in magnitude of 63\% and 73\%, respectively. Relative RMSE also falls, from 18.1\% to 7.4\% and 6.5\%, respectively, so the improvement extends beyond mean bias, and 95\% coverage rises from 0.82 to 0.90 under blackout and 0.96 under pulsing. mROI bias remains within about 2\% under all three schedules. The difference between blackout and pulse, 1.0 percentage point (paired MCSE 0.9), gives little evidence that either performs better on this measure. As \citet{sun2017geo} note, ROAS and mROAS depend on the flighting strategy of media spending; here, low-exposure weeks improve information about the zero-spend counterfactual. The always-on channel in Scenario~4 also appears, with identical settings, spending and noise, in Scenarios~1 ($K=150$) and 3 ($\beta=1{,}500$); only the other two channels in each dataset differ. Its mean ROI bias is $-9.5\%$ in Scenario~1 and $-9.3\%$ in Scenario~3 (Table~\ref{tab:main}), in line with the $-9.7\%$ here within Monte Carlo error. With spending generated independently across channels, the other channels in a dataset therefore have little effect on a channel's average recovery.

With a continuously active channel, factors such as baseline demand, advertising amplitude and saturation can offset one another over the observed positive range. Consecutive dark weeks lower adstock-adjusted exposure and give the model direct information about the response near zero. The improvement extends to all three response parameters (Table~\ref{tab:parameters}): $K$ bias falls from $+15.4\%$ under always-on spending to $+7.1\%$ under blackout and $+6.5\%$ under pulsing, carryover bias from $-7.9\%$ to $-3.1\%$ and $-1.0\%$, and amplitude bias from $-3.6\%$ to $-0.3\%$ and $+0.1\%$.

\begin{figure}[htbp]
\centering
\includegraphics[width=\linewidth]{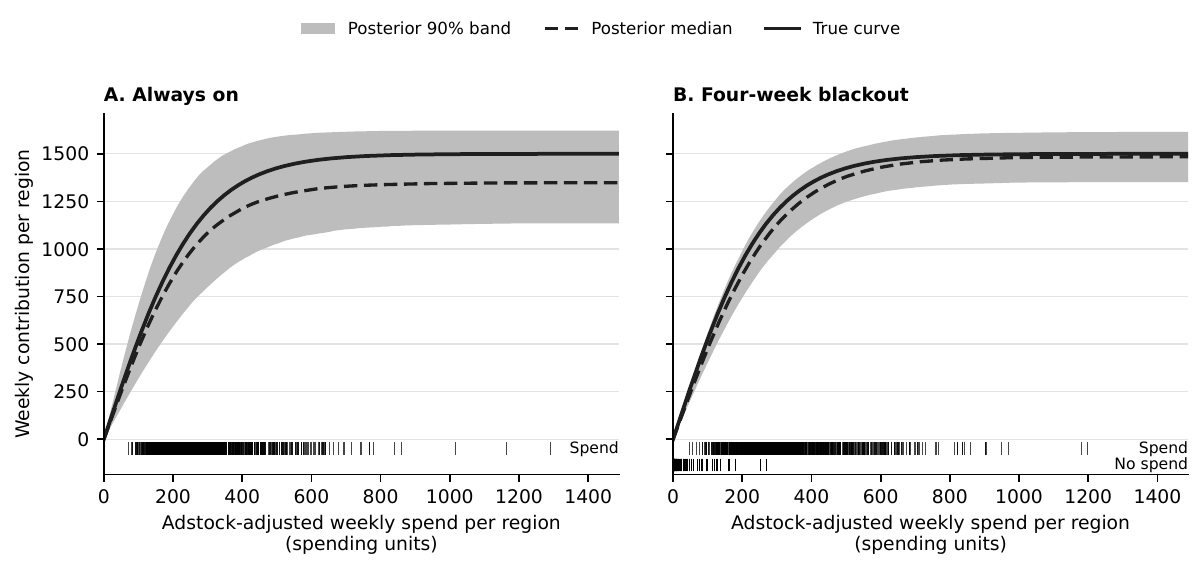}
\caption{Posterior response curves against observed exposure for (A) always-on and (B) four-week blackout channels (10 regions, 104 weeks). The example is the first simulated dataset of Scenario~4. Curves show the fitted posterior median and central 90\% credible band for this dataset, together with the generating response. Exposure ticks show the dataset's region-week adstock-adjusted exposure, computed at the generating (true) carryover parameter $\alpha_m$; ticks distinguish weeks with and without nominal expenditure, and exposure during dark weeks may remain positive because of carryover.}
\label{fig:posterior-responses}
\end{figure}

Figure~\ref{fig:posterior-responses} illustrates the mechanism using the first simulated dataset of Scenario~4. With always-on spending (panel~A), observed exposure never falls below about 70, the posterior band is wide, and the median curve lies well below the generating response. Curves that fit the observed range similarly can diverge between zero and the lowest observed exposure. With a four-week blackout (panel~B), the dark weeks add exposures near zero; the posterior median nearly coincides with the generating response, and the band is much narrower. Observations near zero pin down the start of the curve, which in turn constrains its shape and plateau. This resembles the curves in \citet[Fig.~2]{chan2017challenges}, which fit the observed range similarly but diverge at higher spending levels.

However, the measurement improvement has a performance cost in this fixed-budget reallocation. True ROI is 3.71 under always-on spending, 3.57 under blackout and 3.09 under pulsing, 3.8\% and 16.7\% lower, respectively. Because the logistic saturation curve is concave (Section~\ref{sec:response}), concentrating the same budget into fewer active weeks places more spending where marginal returns are low. This agrees with classic scheduling results favoring even spending under diminishing returns \citep{sasieni1971optimal}; other response dynamics, such as S-shaped response or wear-out, can instead favor pulsing \citep{mahajan1986advertising,feinberg1992pulsing,naik1998planning}. Concentrating spending also raises the maximum expenditure used for scaling, which shifts the default prior on $K_m$; Section~\ref{sec:priorsensitivity} shows that the advantage of dark weeks does not come from this shift.

\subsection{Geographic and temporal panel dimensions}\label{sec:panels}

\begin{table}[htbp]
\centering\footnotesize
\begin{threeparttable}
\caption{Recovery by panel size and spending schedule. \% Bias is mean relative error, as a percentage of the true value; coverage refers to 95\% posterior credible intervals.}\label{tab:panels}
\setlength{\tabcolsep}{2.8pt}
\begin{tabular}{@{}lrrrrrrrrr@{}}\toprule
&\multicolumn{3}{c}{Always on}&\multicolumn{3}{c}{Blackout}&\multicolumn{3}{c}{Pulse}\\
\cmidrule(lr){2-4}\cmidrule(lr){5-7}\cmidrule(l){8-10}
Panel&\% Bias (MCSE)&Cov.&Width&\% Bias (MCSE)&Cov.&Width&\% Bias (MCSE)&Cov.&Width\\\midrule
\multicolumn{10}{@{}l}{\emph{A. Total ROI}}\\
10 regions, 104 weeks&$-9.7$ (1.5)&0.82&52&$-3.6$ (0.7)&0.90&26&$-2.6$ (0.6)&0.96&24\\
15 regions, 104 weeks&$-7.9$ (1.1)&0.88&43&$-2.0$ (0.5)&0.95&22&$-0.6$ (0.4)&0.97&20\\
30 regions, 104 weeks&$-3.2$ (0.8)&0.93&32&$-1.6$ (0.4)&0.87&15&$-0.8$ (0.3)&0.93&14\\
10 regions, 52 weeks&$-16.9$ (2.0)&0.75&66&$-4.9$ (1.0)&0.94&38&$-3.4$ (0.9)&0.96&33\\
10 regions, 156 weeks&$-7.1$ (1.0)&0.91&43&$-2.3$ (0.5)&0.97&22&$-1.7$ (0.5)&0.90&19\\
National, 104 weeks&$+73.0$ (10.7)&1.00&757&$-2.9$ (1.0)&0.91&34&$-0.2$ (1.0)&0.98&36\\
\midrule
\multicolumn{10}{@{}l}{\emph{B. Marginal ROI}}\\
10 regions, 104 weeks&$-2.0$ (0.8)&0.90&29&$+2.1$ (0.7)&0.95&27&$+1.7$ (0.8)&0.98&35\\
15 regions, 104 weeks&$-0.4$ (0.6)&0.94&24&$+0.6$ (0.5)&0.96&22&$+2.8$ (0.7)&0.92&29\\
30 regions, 104 weeks&$-0.8$ (0.4)&0.96&17&$+0.5$ (0.4)&0.94&16&$+1.5$ (0.5)&0.96&21\\
10 regions, 52 weeks&$-1.1$ (1.3)&0.92&43&$+2.9$ (1.0)&0.96&39&$+8.3$ (1.4)&0.91&51\\
10 regions, 156 weeks&$-1.0$ (0.5)&0.98&24&$+0.9$ (0.6)&0.92&22&$+3.8$ (0.8)&0.90&29\\
National, 104 weeks&$-17.2$ (2.5)&0.86&91&$-4.2$ (1.9)&0.95&68&$+2.2$ (2.4)&0.93&78\\
\end{tabular}
\begin{tablenotes}[flushleft]\footnotesize
\item[] Width is the mean 95\% posterior credible-interval width (\% of true ROI or mROI). National summaries are based on the 95 fits retained under the national rule in Section~\ref{sec:estimation}; all regional rows use 100 datasets. National bias entries use posterior means; Section~\ref{sec:national} also reports the median relative error of posterior medians.
\end{tablenotes}
\end{threeparttable}
\end{table}

\begin{figure}[htbp]
\centering
\includegraphics[width=\textwidth]{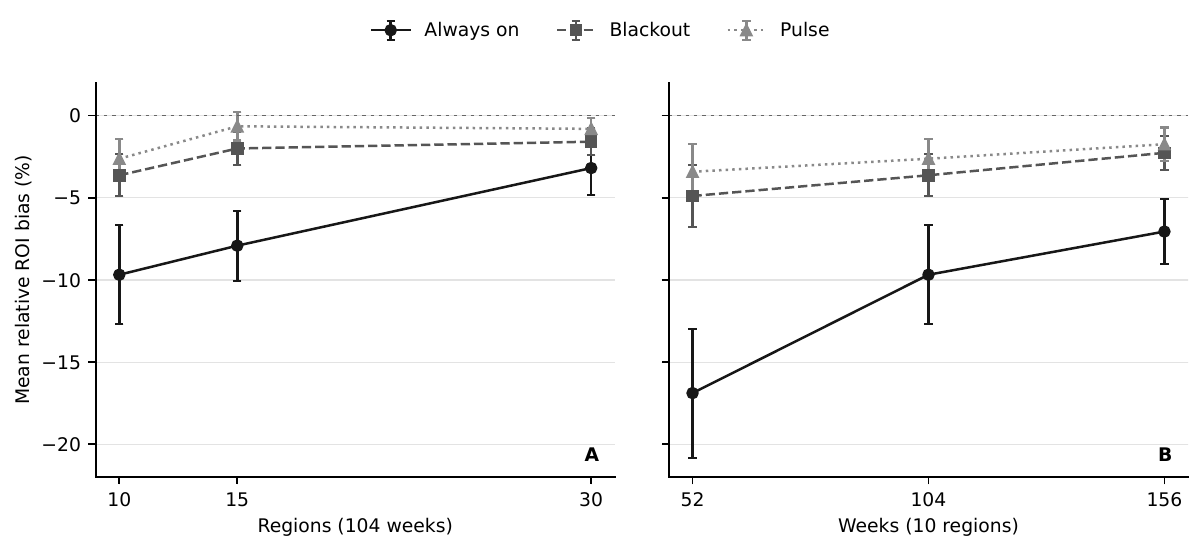}
\caption{Total ROI bias across regional-panel dimensions: (A) varying the number of regions with 104 weeks and (B) varying observed weeks with 10 regions. Points are mean relative biases and whiskers are $\pm1.96$ MCSEs. National aggregation is excluded because the aggregate response is not generally in the regional model family.}\label{fig:panels}
\end{figure}

Increasing geographic or temporal coverage reduces mean ROI bias, most strongly under always-on spending (Table~\ref{tab:panels}, Figure~\ref{fig:panels}). Tripling the number of regions from 10 to 30 at 104 weeks reduces always-on bias from $-9.7\%$ to $-3.2\%$, with coverage rising from 0.82 to 0.93. Lengthening the series has a similar effect: bias falls from $-16.9\%$ at 52 weeks to $-9.7\%$ at 104 weeks and $-7.1\%$ at 156 weeks. Interval widths shrink more slowly than bias, from 52\% to 32\% of true ROI with 30 regions, so coverage improves as panels grow. These gains are consistent with the reduction in prior-driven bias with longer panels in \citet{jin2017bayesian} and the tighter intervals from geographic data in \citet{sun2017geo}.

By comparison, a four-week blackout in the original 10-region panel achieves a reduction similar to that of 30 regions ($-3.6\%$) without additional observations. Under the intermittent schedules, ROI bias stays below 5\% in magnitude in every regional panel, with coverage between 0.87 and 0.97.\footnote{The lowest value, 0.87 for blackout with 30 regions (MCSE 0.034), is about 2.4 MCSEs below 0.95. Because mean bias there is small ($-1.6\%$), the shortfall mainly reflects intervals that are somewhat too narrow rather than biased estimates.} The information gained depends on the range of observed spending and on nonredundant variation, not just sample size: \citet{sun2017geo} discuss distinct expenditure patterns across regions, while \citet{wang2017hierarchical} show how pooling brands broadens the range of observed spending.

At equal observation counts, the configurations with 15 regions over 104 weeks and 10 regions over 156 weeks (1,560 region-weeks each) have similar always-on ROI biases ($-7.9\%$ and $-7.1\%$, respectively), as well as similar biases for the blackout and pulse schedules. With 200 datasets per panel, the only comparison extended beyond 100, their always-on ROI biases differ by $-0.98$ percentage points, with a 90\% unpaired interval from $-2.80$ to $+0.84$, inside the prespecified $\pm3$-point equivalence margin; the same holds for blackout and pulse. In this comparison, with independently generated regional spending, adding regions or adding weeks gave similar improvements; the larger gain with 30 regions is consistent with its larger number of observations (3,120 region-weeks). mROI is generally less sensitive to panel size, but the short 52-week pulsed panel is an exception: its mROI bias reaches $+8.3\%$ (MCSE 1.4).

\subsection{National aggregate}\label{sec:national}

National always-on total ROI was poorly recovered (Table~\ref{tab:panels}). National fits were also harder to sample, and 95 of 100 were retained (Appendix~\ref{app:diagnostics}). The mean relative error of the posterior-mean ROI was $+73.0\%$, but this figure is driven by a few strongly right-skewed posteriors; the typical fit underestimated ROI, with a median relative error of $-18.8\%$ for the posterior medians. Coverage of 1.00 reflects very wide intervals, not accurate estimates. National mROI was also less well recovered than in the regional panels, with a bias of $-17.2\%$ and coverage of 0.86. These difficulties are consistent with the weaker expenditure variation in national data discussed by \citet{sun2017geo}. In their simulations, however, the national model overestimated average ROAS, whereas the typical fit here underestimates it; the direction depends on the data-generating setting and on the summary used.

Blackout and pulsing produce much smaller national ROI biases ($-2.9\%$ and $-0.2\%$, respectively). Because each intermittent channel's dark weeks fall in the same weeks in every region, national spending also drops to zero in those weeks. Always-on spending instead varies independently across regions, so summing it cancels much of the variation and leaves a smoother national series that stays far from zero. Because aggregation also changes the nonlinear response form and scaling, this is not a pure comparison of sample sizes or geographic information. Nevertheless, synchronized dark weeks markedly improve national ROI recovery in this aggregate-data workflow.

\subsection{Robustness: regional-effect model}\label{sec:heterogeneity}

Introducing heterogeneous media effects does not change the ordering of the spending schedules. When regional effects vary in the data, mean ROI bias under the regional-effect model is $-12.4\%$ for always on, $-3.9\%$ for blackout and $-2.7\%$ for pulse. On the same datasets, the common-effect fit yields $-11.9\%$, $-4.1\%$ and $-2.5\%$, respectively, so the differences between the two models are small relative to the improvement from dark weeks.

For region-level inference, the common-effect model is inadequate when effects vary: its region-level ROI rankings barely track the truth (rank correlation 0.21--0.26), and coverage of the population effect (the mean media amplitude across regions) is only 0.63--0.79. Under the regional-effect model, rank correlations are 0.71 for always on, 0.83 for blackout and 0.90 for pulse, coverage is 0.91--0.97, and region-level relative RMSE of ROI falls from 23.5\% under always-on spending to 16.0\% under blackout and 11.7\% under pulsing. Dark weeks therefore also improve the measurement and ranking of regional returns.

\subsection{Prior sensitivity: saturation priors expressed in spending units}\label{sec:priorsensitivity}
Scenario~7 refits the same datasets under the three alternative spending-unit saturation priors in Table~\ref{tab:scenario7priors}. Table~\ref{tab:priorcompare} compares return recovery. It supports two conclusions. First, the advantage of dark weeks is not an artifact of the default prior shifting with maximum spend: under the spending-unit prior, which removes that shift, blackout and pulsing still recover total ROI much better than always-on spending. Second, dark weeks make total ROI much less sensitive to the prior's location and spread, whereas always-on ROI changes substantially when either is varied.
\begin{table}[!htbp]\centering\scriptsize
\caption{ROI and mROI recovery under the default and three spending-unit saturation priors, fitted to the same datasets. The prior distributions and fitted panels are specified in Table~\ref{tab:scenario7priors}. ``Wider'' and ``Low-centered'' denote the corresponding spending-unit priors in that table. \% Bias is mean relative error as a percentage of the true value, with MCSE in parentheses; Cov.\ is empirical coverage of 95\% credible intervals. Each row uses 100 datasets.}\label{tab:priorcompare}
\setlength{\tabcolsep}{4.5pt}
\begin{tabular}{@{}llrrrrrr@{}}\toprule
&&\multicolumn{2}{c}{Always on}&\multicolumn{2}{c}{Blackout}&\multicolumn{2}{c}{Pulse}\\
\cmidrule(lr){3-4}\cmidrule(lr){5-6}\cmidrule(l){7-8}
Panel&Prior&\% Bias (MCSE)&Cov.&\% Bias (MCSE)&Cov.&\% Bias (MCSE)&Cov.\\\midrule
\multicolumn{8}{@{}l}{\emph{A. Total ROI}}\\
10 regions, 104 weeks&Default&$-9.7$ (1.5)&0.82&$-3.6$ (0.7)&0.90&$-2.6$ (0.6)&0.96\\
&Spending-unit&$-9.3$ (1.6)&0.84&$-3.0$ (0.7)&0.91&$-1.7$ (0.6)&0.97\\
&Wider&$-3.8$ (1.7)&0.90&$-1.9$ (0.7)&0.92&$-1.2$ (0.6)&0.98\\
&Low-centered&$+5.3$ (1.9)&0.94&$-0.4$ (0.7)&0.98&$-0.7$ (0.6)&0.98\\
10 regions, 52 weeks&Default&$-16.9$ (2.0)&0.75&$-4.9$ (1.0)&0.94&$-3.4$ (0.9)&0.96\\
&Spending-unit&$-17.7$ (1.9)&0.78&$-4.5$ (1.0)&0.96&$-2.0$ (0.9)&0.96\\
10 regions, 156 weeks&Default&$-7.1$ (1.0)&0.91&$-2.3$ (0.5)&0.97&$-1.7$ (0.5)&0.90\\
&Spending-unit&$-6.3$ (1.0)&0.92&$-1.7$ (0.5)&0.98&$-1.0$ (0.5)&0.94\\
30 regions, 104 weeks&Default&$-3.2$ (0.8)&0.93&$-1.6$ (0.4)&0.87&$-0.8$ (0.3)&0.93\\
&Spending-unit&$-2.2$ (0.8)&0.92&$-1.2$ (0.4)&0.87&$-0.4$ (0.3)&0.95\\
\midrule
\multicolumn{8}{@{}l}{\emph{B. Marginal ROI}}\\
10 regions, 104 weeks&Default&$-2.0$ (0.8)&0.90&$+2.1$ (0.7)&0.95&$+1.7$ (0.8)&0.98\\
&Spending-unit&$-2.0$ (0.8)&0.91&$+1.4$ (0.7)&0.95&$-0.6$ (0.8)&0.97\\
&Wider&$-2.3$ (0.8)&0.90&$+0.3$ (0.7)&0.96&$-2.0$ (0.9)&0.98\\
&Low-centered&$-2.9$ (0.8)&0.90&$-1.4$ (0.7)&0.97&$-4.0$ (0.9)&0.93\\
10 regions, 52 weeks&Default&$-1.1$ (1.3)&0.92&$+2.9$ (1.0)&0.96&$+8.3$ (1.4)&0.91\\
&Spending-unit&$-1.0$ (1.3)&0.95&$+2.5$ (1.0)&0.95&$+5.1$ (1.4)&0.96\\
10 regions, 156 weeks&Default&$-1.0$ (0.5)&0.98&$+0.9$ (0.6)&0.92&$+3.8$ (0.8)&0.90\\
&Spending-unit&$-1.1$ (0.5)&0.99&$+0.3$ (0.6)&0.93&$+2.1$ (0.8)&0.89\\
30 regions, 104 weeks&Default&$-0.8$ (0.4)&0.96&$+0.5$ (0.4)&0.94&$+1.5$ (0.5)&0.96\\
&Spending-unit&$-0.9$ (0.4)&0.96&$+0.1$ (0.4)&0.94&$+0.5$ (0.5)&0.96\\\bottomrule
\end{tabular}
\end{table}

\paragraph{Schedules and panel dimensions.} Under the default prior, concentrating spending raises $x_{m,\max}$ and shifts the implied prior on $K_m$ upward: the true $K_m=150$ lies far in its lower tail, at percentiles of about 0.8, 0.3 and 0.006 under always-on, blackout and pulsed spending (median across Scenario~4 datasets). The intermittent schedules nonetheless recover ROI better. Under the spending-unit prior, which removes this shift, always-on ROI bias in the reference panel is $-9.3\%$, against $-3.0\%$ for blackout and $-1.7\%$ for pulse. These gains of 6.3 and 7.6 points are close to the 6.1 and 7.1 points under the default prior, so the shift in the prior does not explain the benefit of dark weeks. Larger panels also still help: always-on bias falls from $-17.7\%$ at 52 weeks to $-6.3\%$ at 156 weeks, and from $-9.3\%$ with 10 regions to $-2.2\%$ with 30, similar to the gains under the default prior. The benefit of larger panels therefore does not come from the default prior's shift either.

\paragraph{Prior location.} Moving the spending-unit prior's median below the truth (46 instead of 486) reverses the sign of always-on ROI bias, from $-9.3\%$ to $+5.3\%$ (paired shift $+14.6$ percentage points, MCSE 0.55), with coverage rising from 0.84 to 0.94. Blackout and pulse shift much less, by 2.7 and 1.0 points, to $-0.4\%$ and $-0.7\%$, respectively. In this design, the direction of always-on ROI bias followed the prior's location, whereas dark weeks made ROI much less sensitive to it. The two biases differ in size, but the priors are not symmetric around the truth (the true $K_m$ lies at the 0.8th percentile of one and near the 95th of the other), so the difference should not be read as a general tendency toward under- or overestimation. mROI changes little: moving from the spending-unit to the low-centered prior shifts its bias by $-0.9$, $-2.8$ and $-3.4$ percentage points for always-on, blackout and pulse, respectively.

\paragraph{Prior dispersion.} In the reference panel, the wider prior, which keeps the spending-unit median but increases its spread, reduces always-on ROI bias from $-9.3\%$ to $-3.8\%$ and raises coverage from 0.84 to 0.90, even though the true $K_m=150$ moves only from the 0.8th to the 5.4th percentile of the prior. Blackout and pulse change less, by 1.1 and 0.5 percentage points, because their low-exposure observations already inform the response near zero. Widening the prior is therefore not a substitute for informative spending variation: a wider prior changes the assumptions, whereas dark weeks add information about the zero-spend response. Always-on mROI barely changes across the default, spending-unit and wider priors ($-2.0\%$, $-2.0\%$ and $-2.3\%$), even as total ROI moves substantially.

\section{Discussion}\label{sec:discussion}
\subsection{Local response and total attribution require different information}

The simulations separate two questions that MMMs are often expected to answer together: how revenue responds to changes near current spending, and how much revenue a channel generated in total. Always-on spending can inform the first but says much less about the second, which requires the response at zero exposure. Within the observed range, factors such as baseline demand, advertising amplitude and saturation can offset one another, so mROI remains stable while total ROI is biased. Where the data say little about the response near zero, the saturation prior fills the gap (Section~\ref{sec:priorsensitivity}). This is consistent with \citet{jin2017bayesian}, who find the fitted Hill curve relatively insensitive to the prior on $K$ within the observed spend range: that holds for mROI, but not for total ROI, which depends on extrapolation toward zero. Across Scenarios~1--3, mROI was recovered well even when the individual response parameters were not, and total ROI fell in between: less reliable than mROI, but with errors typically smaller than those in $K$. The gap is largest for weak-signal channels and for channels whose saturation prior is poorly placed. mROI is not immune to limited information, as the 52-week pulsed panel shows, but for weak-signal channels and channels with a poorly placed saturation prior it is consistently the more reliable of the two. These errors arise even under favorable conditions: a correctly specified model, spending independent of demand, and two years of regional data. The distinction matters for decisions: reallocating budget across channels relies mainly on mROI, which was recovered well, whereas deciding whether to keep or cut a channel relies on total ROI, which was poorly recovered under always-on spending.

Good in-sample fit does not validate total ROI. In posterior predictive checks on 20 datasets from the spending-schedule experiment (Scenario~4; Appendix~\ref{app:diagnostics}), the fitted models reproduced the observed revenue well: about 95\% of observations fell inside the 95\% posterior predictive intervals, and Bayesian $R^2$ ranged from 0.69 to 0.84. Yet always-on ROI error ranged from $-24\%$ to $+24\%$ and was unrelated to either measure of fit.

\subsection{Spending schedules create a measurement--performance trade-off}

Reallocating a fixed budget to create low-exposure periods improves estimation but can lower true returns, because concentrating spending under a concave response places more of it where marginal returns are small (Section~\ref{sec:schedules}). The trade-off is uneven: a four-week annual blackout achieves most of the improvement available from pulsing (a 63\% rather than 73\% reduction in ROI bias) at a much smaller cost in true return (3.8\% rather than 16.7\%).

Spending patterns are therefore part of measurement design, even when chosen for business reasons. Managers can weigh the information gained against the revenue lost, and consider alternatives such as controlled regional variation \citep{vaver2011measuring}, go-dark geo-experiments \citep{heusch2026structural}, or calibration with lift experiments \citep{zhang2024returnpriors}. Dark weeks placed in the low season may be confounded with seasonality unless the model accounts for seasonal demand. Because the simulations reallocate a fixed budget, dark weeks are an option for measurement design, not a recommendation to stop advertising.

\subsection{Implications for marketing analytics}\label{sec:implications}

Table~\ref{tab:practicalchecks} summarizes five practical checks before interpreting MMM returns. They address different sources of uncertainty and should be considered together rather than as pass--fail tests.

\begin{table}[H]
\centering\footnotesize
\caption{Five practical checks before interpreting total and marginal ROI. These are diagnostic actions, not universal acceptance thresholds.}\label{tab:practicalchecks}
\setlength{\tabcolsep}{5pt}
\renewcommand{\arraystretch}{1.15}
\begin{tabularx}{\linewidth}{@{}>{\raggedright\arraybackslash}p{0.19\linewidth}>{\raggedright\arraybackslash}p{0.53\linewidth}X@{}}
\toprule
\textbf{Check} & \textbf{What analysts should do} & \textbf{Evidence} \\
\midrule
1. Separate ROI and mROI & Report total and marginal returns separately; compare their estimates and 95\% interval widths. & Tables~\ref{tab:main}, \ref{tab:panels} \\
2. Test saturation priors & Specify $K_m$ priors in spending units; vary location and spread; compare total ROI. & Table~\ref{tab:priorcompare} \\
3. Inspect low exposure & Plot adstock-adjusted exposure and response curves; assess the extrapolation to zero. & Figures~\ref{fig:saturation-curves}, \ref{fig:posterior-responses} \\
4. Compare data designs & Assess whether more weeks or regions add exposure support; weigh dark-week information against revenue cost. & Table~\ref{tab:panels}; Section~\ref{sec:schedules} \\
5. Run synthetic-data checks & Simulate revenue under plausible parameters and the planned spend history; refit and compare with true ROI. & Sections~\ref{sec:design}, \ref{sec:results} \\
\bottomrule
\end{tabularx}
\end{table}

The first two checks matter most for always-on channels. In our regional panels, total ROI intervals were about 1.6--1.9 times as wide as mROI intervals under always-on spending, but at most about as wide under blackout and pulsing. A relatively wide total ROI interval is a warning about the zero-spend counterfactual, although comparable widths do not prove accuracy. Because the true $K_m$ is unknown, the prior's location and spread should be checked against domain knowledge or experimental evidence (Section~\ref{sec:priorsensitivity}). Prior predictive checks help but are not sufficient: in our simulations they flagged only the clearly misplaced low-centered prior (Appendix~\ref{app:diagnostics}). They show whether a prior implies plausible returns, not whether the response curve it implies near zero spending is correct; low-exposure periods or experiments are needed for that. The third and fourth checks assess whether the data support the extrapolation to zero (Figure~\ref{fig:posterior-responses}), and the fifth tests whether a planned design can recover returns under plausible conditions, as part of a Bayesian workflow \citep{gelman2020workflow}.

When regional heterogeneity is plausible or region-level results matter, partially pooled, region-specific media amplitudes are preferable: with heterogeneous effects, the common-effect model misranks regions and undercovers the population effect (Section~\ref{sec:heterogeneity}). A PyMC-Marketing 1.5.0 implementation of this specification is included in the code repository (see Data and code availability). This specification does not replace variation in spending, such as dark weeks, and its region-specific amplitudes make the model harder to sample, so convergence diagnostics need particular care.

\subsection{Limitations and further research}

The reported biases arise under deliberately favorable conditions: correctly specified response functions, spending independent of demand, relatively media-rich panels of similar regions, independent channels, Gaussian noise, and no seasonality or time-varying confounding. The simulations also assume time-invariant baselines and media effects, although PyMC-Marketing supports time-varying parameters. Real applications add correlated media, budgets that respond to demand \citep{chen2018bias,heusch2026endogenous}, measurement error and misspecification, and dark weeks placed in low-demand periods may be confounded with seasonality. The gains from additional regions also assume that regional spending varies independently; coordinated national campaigns add less information, as the national results illustrate.

The study is also limited in scope. It uses one implementation (PyMC-Marketing), three channels, fixed noise, spending and carryover settings (Section~3.1), and logistic saturation, and lets only media amplitudes vary across regions; 100 replications resolve the main differences but not small coverage contrasts \citep{morris2019simulation}. Among the priors, we varied only the saturation prior, and only within gamma priors on the saturation rate; the carryover prior may also matter at strong carryover (Section~\ref{sec:saturation-results}). Extensions could consider other response functions and implementations, endogenous spending and correlated media, and dark weeks coordinated across channels. Calibration with lift experiments, through informative priors or additional likelihood terms \citep{wang2017hierarchical,zhang2024returnpriors}, offers a complementary route to anchoring the response curve and is a natural next step.

\section{Conclusion}\label{sec:conclusion}

Reliable total ROI requires information about the advertising response near zero exposure, not only accurate estimates at the spending levels normally observed. Under always-on spending, mROI was recovered well but total ROI was not, because without low-exposure observations the response near zero, and hence total ROI, depends strongly on the saturation prior. Moving the median of the saturation prior on $K_m$ from above to below the true value (from 486 to 46, against a true 150) shifted always-on ROI bias by 14.6 percentage points, compared with at most 2.7 points under blackout and pulsing. Under every prior, always-on spending recovered total ROI worst, but the always-on magnitudes are conditional on the prior and should not be read as general estimates. With the same budget, a four-week annual blackout reduced ROI bias from $-9.7\%$ to $-3.6\%$, about as much as tripling the number of regions, and two-on/two-off pulsing to $-2.6\%$; concentrating spending lowered true revenue per dollar, by 3.8\% under the blackout and 16.7\% under pulsing. Spending history is therefore part of the statistical evidence behind an MMM. Analysts should evaluate total ROI and mROI separately, inspect how close adstock-adjusted exposure comes to zero, examine saturation priors in spending units, and test planned designs through synthetic-data simulations before basing decisions on total ROI. These results hold for the tested saturation family and spending schedules; they do not guarantee recovery under other conditions.

\section*{Acknowledgements}
We thank Amir Nasrollahzadeh, Juan Carranza and Luka Pecoraro of Blend360, and Juan Camilo Orduz of PyMC Labs, for their careful reading and insightful comments, which substantially improved the paper. We are also grateful to Pip Courbois, Caroline Caldwell and Joe Foran, also at Blend360, for supporting this research and its internal review.

\Needspace{18\baselineskip}
\section*{Declarations and replication materials}

\noindent\textbf{Data and code availability.} Simulation code, seeds, dependency versions, post-processing scripts and a PyMC-Marketing implementation of the recommended specification are available at \url{https://github.com/BLEND360/bayesian-mmm-roi-recovery-paper}. All data are simulated; no proprietary or client data were used.

\noindent\textbf{Funding.} This research received no specific grant from any funding agency.

\noindent\textbf{Competing interests.} A.Q. is employed by Blend360, an AI services firm that provides marketing mix modeling solutions. E.L. declares no competing interests.

\noindent\textbf{Use of AI tools.} The authors used Claude (Anthropic) to assist with code development and language editing. The authors designed the study, verified all code and results, and take full responsibility for the content.

\begingroup\sloppy\emergencystretch=2em\setstretch{1.0}
\bibliographystyle{apalike}
\bibliography{Bayesian_MMM_tone_revised_references}
\endgroup

\appendix
\section*{Appendices}
\section{Diagnostics and predictive checks}\label{app:diagnostics}
\setcounter{table}{0}\setcounter{figure}{0}
\renewcommand{\thetable}{\Alph{section}\arabic{table}}
\renewcommand{\thefigure}{\Alph{section}\arabic{figure}}

\paragraph{Regional fits.} All 100 datasets were retained in every regional configuration of Scenarios~1--5, every prior-and-panel configuration of Scenario~7, and the Scenario~1 diagnostic refits (Appendix~\ref{app:scenario1diagnostic}). In Scenario~6, 99 of 100 regional-effect fits were retained; including the excluded fit does not change the findings.

\paragraph{National fits.} National fits used target acceptance 0.99 and maximum tree depth 12, with the same $\widehat R$ and BFMI limits as regional fits but allowing up to 1\% divergent transitions, and were not refitted. They were harder to sample: all but five had at least one divergent transition, though usually few (median 9 of 4,000), and five fits exceeding the 1\% limit were excluded. Including them gives national ROI biases of $+79.5\%$, $-2.6\%$ and $0.0\%$ under always-on, blackout and pulsed spending, respectively, with the same ordering of schedules.

\paragraph{Convergence of reported quantities.} Diagnostics were computed with ArviZ \citep{kumar2019arviz}. For the reported quantities (ROI, mROI, $K_m$, $\alpha_m$ and $\beta_m$), the largest $\widehat R$ among retained fits in Scenarios~1--5 and 7 was 1.04, and nearly all had at least 400 bulk effective draws. In the few fits with fewer, the additional sampling error was small compared with the variation of estimates across datasets, so it has little effect on the reported summaries. In every regional configuration, $\widehat R>1.01$ was more frequent for the regional intercepts (21--64\% of fits) than for the reported quantities (5--45\%). Excluding fits with $\widehat R>1.01$ or tail ESS $<400$ for any reported quantity changed ROI and mROI bias, RMSE and coverage by no more than 1.8 Monte Carlo standard errors in any configuration (at most 2.3 percentage points in bias and 0.04 in coverage). The main results use all fits passing the primary screen in Section~\ref{sec:estimation}.

\paragraph{Prior predictive checks.} For the 100 reference-panel datasets of Scenarios~4 (spending schedules) and 1 (saturation levels), we drew 2,000 parameter sets from each prior, without fitting, and computed ROI and mROI (Eqs.~\eqref{eq:roi}--\eqref{eq:mroi}) on each dataset's actual spending (Table~\ref{tab:priorpredictive}). The default, spending-unit and wider priors expect returns several times the truth: the true ROI lies at the 6th--21st percentiles and the true mROI at the 6th--12th. The negative ROI bias under always-on spending therefore does not come from a prior that favors low returns. The data constrain the response only over the observed spending range; how it extends to zero follows the saturation prior, which places most of its mass on $K$ above the true value and so implies a flatter curve and less incremental revenue. Across saturation levels (Panel~B), the prior predictive ROI barely changes while the true ROI falls from 3.71 to 1.31. Under the spending-unit prior, the three schedules have nearly identical prior predictive distributions, yet dark weeks still recover ROI best, so the ranking comes from the data. The low-centered prior shifts ROI upward and mROI downward, placing the true ROI just below the lower limit of its 90\% interval; a check against a plausible ROI range could flag this prior, but not the default, spending-unit or wider priors. The high level and width of these distributions come mainly from the amplitude prior.

\begin{table}[H]
\centering
\scriptsize
\begin{threeparttable}
\caption{Prior predictive ROI and mROI in the reference panel. Medians and 90\% intervals are computed per dataset and summarized by the median across 100 datasets; ``Pct.'' is the percentile of the true value in the prior predictive distribution. Prior labels as in Table~\ref{tab:scenario7priors}.}\label{tab:priorpredictive}
\setlength{\tabcolsep}{3.4pt}
\begin{tabular}{@{}llrrcrrc@{}}
\toprule
Prior & Design & True ROI & Median ROI (90\% interval) & Pct. & True mROI & Median mROI (90\% interval) & Pct.\\
\midrule
\multicolumn{8}{@{}l}{\emph{Panel A. Spending schedules (Scenario 4)}}\\
Default & Always on & 3.71 & 14.5 (1.2--59.0) & 15.7 & 1.78 & 12.7 (1.1--44.9) & 8.6\\
 & Blackout & 3.58 & 12.6 (1.0--52.1) & 17.2 & 1.64 & 11.0 (0.9--40.3) & 9.0\\
 & Pulse & 3.08 & 8.7 (0.7--35.8) & 21.0 & 1.24 & 7.6 (0.6--27.8) & 9.8\\
\addlinespace[2pt]
Spending-unit & Always on & 3.71 & 14.6 (1.2--59.8) & 15.5 & 1.78 & 12.7 (1.1--45.0) & 8.5\\
 & Blackout & 3.58 & 14.3 (1.2--58.2) & 15.1 & 1.64 & 12.1 (1.0--42.8) & 8.0\\
 & Pulse & 3.08 & 13.5 (1.1--52.2) & 13.7 & 1.24 & 10.0 (0.9--34.2) & 7.1\\
\addlinespace[2pt]
Wider & Always on & 3.71&13.5 (0.8--68.5)&19.6&1.78&11.3 (0.7--45.0)&11.7\\
& Blackout & 3.58&13.3 (0.8--66.5)&19.4&1.64&10.8 (0.7--42.7)&11.1\\
& Pulse & 3.08&12.5 (0.8--57.4)&17.5&1.24&8.7 (0.6--33.1)&9.6\\
\addlinespace[2pt]
Low-centered & Always on & 3.71&48.6 (4.4--142.4)&4.2&1.78&2.3 (0.1--26.0)&45.1\\
& Blackout & 3.58&45.8 (4.2--136.8)&4.3&1.64&2.6 (0.2--24.0)&37.7\\
& Pulse & 3.08&37.3 (3.4--117.8)&4.5&1.24&5.2 (0.3--21.3)&16.7\\
\midrule
\multicolumn{8}{@{}l}{\emph{Panel B. Saturation levels (Scenario 1)}}\\
Default & $K=150$ & 3.71 & 13.0 (1.1--52.8) & 17.2 & 1.78 & 11.3 (0.9--39.8) & 9.6\\
 & $K=300$ & 2.38 & 12.8 (1.0--52.6) & 11.5 & 1.83 & 11.1 (0.9--40.0) & 9.9\\
 & $K=600$ & 1.31 & 12.9 (1.0--52.4) & 6.3 & 1.21 & 11.1 (0.9--39.9) & 6.5\\
\bottomrule
\end{tabular}
\end{threeparttable}
\end{table}

\paragraph{Posterior predictive checks.} We took 20 datasets from the spending-schedule experiment (Scenario~4: 10 regions, 104 weeks, default prior) and, for each fit, computed two measures: the share of observed region-weeks inside the 95\% posterior predictive interval, and the Bayesian $R^2$ \citep{gelman2019rsquared}. Across datasets, coverage ranged from 0.948 to 0.962 and the posterior median $R^2$ from 0.69 to 0.84, so every model fitted the observed revenue well. Always-on ROI error nonetheless ranged from $-24\%$ to $+24\%$, and neither measure of fit was related to ROI error (Spearman $|\rho|\leq0.25$ for every schedule). A good fit therefore does not indicate an accurate total ROI.

\section{Additional design details}\label{app:design}

\subsection{National aggregation and return estimands}

The national analysis (Scenario~5c) sums the regional series into one series of 104 weeks. Because true ROI is total incremental revenue divided by total spend, aggregation leaves it unchanged; the same holds for true mROI when all regional spending rises by 1\% together. National and regional estimates can therefore be compared against the same true values. The national model is, however, misspecified, because a sum of regional logistic responses is not itself logistic, so national $K_m$ has no exact true value and national results are evaluated for ROI and mROI only.

\subsection{Equivalence criterion for balanced panel comparisons}

Scenario~5 compares adding regions with adding weeks at equal data volume: 15 regions over 104 weeks against 10 regions over 156 weeks, each with 1,560 region-week observations. Before fitting, we specified that the two designs would be considered equivalent if the 90\% confidence interval for their difference in mean ROI bias lay within $\pm3$ percentage points (two one-sided tests), the smallest difference we considered practically meaningful. This comparison uses 200 datasets per panel.

\subsection{Regional-effect model}

For heterogeneous effects, we simulate $\beta_{g,m}=\beta_m\exp(\tau_m\zeta_{g,m}-\tau_m^2/2)$, with $\zeta_{g,m}\sim\Normal(0,1)$ and $\tau_m=0.3$ (a coefficient of variation of about 0.31), following a log-normal variant in \citet[Section~3.5]{zhang2024returnpriors}. Regional amplitudes stay positive, and the correction $-\tau_m^2/2$ keeps their mean at $\beta_m$. In the fitted hierarchy (Eq.~\eqref{eq:mediahierarchy}), $\mu_m$ sets the median scaled amplitude and $\tau_m$ the between-region variation on the log scale; the implied population mean in revenue units is $y_{\max}\exp(\mu_m+\tau_m^2/2)$. The prior on $\mu_m$ centers the median regional amplitude at 10\% of the outcome scale (90\% prior interval roughly 1\%--120\%), and the half-normal prior on $\tau_m$ regularizes variation across regions; neither was tuned to the generating values. We use a non-centered parameterization for amplitudes and intercepts, which helps sampling when the data say little about regional deviations \citep{papaspiliopoulos2007framework,betancourt2015hmc}. Both the common-effect and regional-effect models are fitted to these data, with saturation and carryover shared across regions; besides aggregate ROI, we evaluate region-level ROI rankings and coverage of the population media effect (Section~\ref{sec:heterogeneity}).

\section{Response-parameter recovery: additional details}\label{app:parameters}

\subsection{Compensating half-saturation and amplitude errors}\label{app:compensation}

In Scenario~1, at $K=600$, the response is nearly linear over the observed exposure range (Figure~\ref{fig:saturation-curves}): $f(x;K)\approx(\log 3)x/(2K)$ for $x$ small relative to $K$. The data therefore mainly constrain the ratio $\beta/K$. Mean bias is $+22.9\%$ for $\beta$ and $+30.7\%$ for $K$, but only $-3.6\%$ (MCSE 1.3) for their ratio, consistent with the small ROI bias of $-1.7\%$; across datasets, the estimates of $\beta$ and $K$ are highly correlated ($r=0.94$). At $K=150$, where the response is far from linear, $K$ bias is smaller ($+15.6\%$) but ROI bias is larger ($-9.5\%$). Accurate total ROI therefore does not require accurate estimates of each parameter, although this compensation does not remove sensitivity to the prior (Appendix~\ref{app:scenario1diagnostic}). \citet{sun2017geo} report similar compensating estimates in their national model.

\subsection{Diagnostic Scenario 1 refits}\label{app:scenario1diagnostic}

Under the default prior, the true $K_m=150$, 300 and 600 of Scenario~1 lie at the 0.8th, 19th and 62nd percentiles of their implied priors, with ROI biases of $-9.5\%$, $-4.6\%$ and $-1.7\%$. To separate prior location from saturation strength, we refitted the same 100 datasets with channel-specific spending-unit priors (Eq.~\eqref{eq:spendingprior}, $a=3$, $r=1$), choosing $x_{\mathrm{ref},m}$ so that each true $K_m$ lies at the 0.8th percentile (implied median about $3.25K_m$). Because these priors use the true $K_m$, they serve only as a diagnostic.

Under these priors, ROI bias was $-9.1\%$ (MCSE 1.6), $-13.0\%$ (0.9) and $-10.6\%$ (0.9) for $K_m=150$, 300 and 600. Compared with the default-prior fits, this is a shift of $-8.4$ (0.4) and $-8.9$ (0.6) percentage points for $K_m=300$ and 600, and ROI coverage fell to 0.78 and 0.85. The $K_m=150$ channel, whose prior barely changed, served as a control: its ROI bias shifted by only $+0.4$ points ($z=1.3$). mROI bias changed by at most 1.4 points. For $K_m=600$, the bias in $K_m$ itself was $+333\%$, with coverage 0.02. With each true $K_m$ at the same prior percentile, the ROI bias no longer shrinks as saturation weakens, so the gradient under the default prior reflects prior location rather than saturation strength.

\subsection{Carryover estimates}\label{app:carryover}

In Scenario~2, the decay rate $\alpha$ is slightly underestimated on average, by 0.016 at a true value of 0.3 and by 0.028 at 0.6. At $\alpha=0$, its posterior mean is about 0.07 above the truth, because the Beta prior places no mass at zero. ROI coverage at $\alpha=0$ is 0.88, with narrower intervals suggesting some overconfidence, but the difference from 0.94 at $\alpha=0.3$ is not conclusive (McNemar $p=0.18$).
\end{document}